\documentclass[12pt]{article}

\usepackage{epstopdf,amsfonts,amsmath,amssymb}
\usepackage{ulem}
\usepackage{graphicx}
\DeclareGraphicsExtensions{.eps}
\usepackage{appendix}

\usepackage{amssymb}
\usepackage{stackengine}
\usepackage{scalerel}
\usepackage{xcolor}

\usepackage{todonotes}

\usepackage{tcolorbox}
\tcbuselibrary{skins}

\usepackage{tikz}
\usetikzlibrary{decorations.markings,arrows.meta}

\makeatletter
\@addtoreset{equation}{section}
\makeatother
\newtheorem{theorem}{Theorem}[section]

\newtheorem{remark}{Remark}[section]
\newtheorem{proposition}{Proposition}[section]
\newtheorem{lemma}{Lemma}[section]
\newtheorem{corollary}{Corollary}[section]
\newtheorem{definition}{Definition}[section]

\def\br{\begin{remark}\rm\small}
\def\er{\end{remark}}
\def\bt{\begin{theorem}}
\def\et{\end{theorem}}
\def\bd{\begin{definition}}
\def\ed{\end{definition}}
\def\bp{\begin{proposition}}
\def\ep{\end{proposition}}
\def\bl{\begin{lemma}}
\def\el{\end{lemma}}
\def\bc{\begin{corollary}}
\def\ec{\end{corollary}}
\def\beaq{\begin{eqnarray}}
\def\eeaq{\end{eqnarray}}

\newcommand{\be}{\begin{equation}}
\newcommand{\ee}{\end{equation}}
\newcommand{\beq}{\begin{equation}}
\newcommand{\eeq}{\end{equation}}
\newcommand{\bea}{\begin{eqnarray}}
\newcommand{\eea}{\end{eqnarray}}

\newcommand{\Tr}{\operatorname{Tr}}

\newcommand{\Proba}{\operatorname{Proba}}

\newcommand{\ii}{{\rm i}\,}

\newcommand{\modsp}{{\mathcal M}}

\newcommand{\ket}[1]{\left| #1 \right\rangle}
\newcommand{\ketext}[1]{\left| \text{#1} \right\rangle}

\makeatletter
\newcommand{\braket}[2]{%
  \@ifnextchar\bgroup
    {\braket@three{#1}{#2}}
    {\left\langle #1 \middle| #2 \right\rangle}%
}
\newcommand{\braket@three}[3]{%
  \left\langle #1 \middle| #2 \middle| #3 \right\rangle
}
\makeatother

\newcommand{\CC}{{\mathbb C}}
\newcommand{\RR}{{\mathbb R}}

\newcommand{\DD}{{\mathcal D}}

\newcommand{\x}{\mathbf{x}}
\newcommand{\X}{\mathbf{X}}
\newcommand{\M}{\mathcal{M}}
\newcommand{\syst}{{(\text{system})}}
\newcommand{\detect}{{(\text{detector})}}
\newcommand{\bath}{{(\text{bath})}}

\newcommand{\td}{\tilde}
\usepackage[style=alphabetic,maxalphanames=4,giveninits,sorting=nyt,%
maxbibnames=99,backend=bibtex]{biblatex}
\renewbibmacro{in:}{}
\usepackage{csquotes}

\usepackage[pdftex]{hyperref}

\usepackage{makeidx}
\makeindex
\usepackage{tocbibind}

\hypersetup{colorlinks,urlcolor=magenta,citecolor=red,linkcolor=blue,filecolor=black}

\begin{document}

\sloppy

\addtolength{\baselineskip}{0.20\baselineskip}
\begin{center}
\vspace{26pt}
{\large \bf {Collapsing the cat by crossing the wall}}
\newline
\vspace{26pt}

{\sl B.\ Eynard}\footnote{Institut de Physique Th\'{e}orique de Saclay, F-91191 Gif-sur-Yvette Cedex, France.}
\footnote{CRM, Centre de recherches math\'ematiques  de Montr\'eal, Montr\'eal, QC, Canada.}
 \hspace*{0.05cm}

\textbf{Abstract:}

We propose a mathematical model of quantum measurement, in which measured states collapse to one of the possible macroscopic outcomes (macroscopic states $\ket{k}$ are weighted by $c_k^N$ so that only the largest $|c_k|$ dominates in the macroscopic large $N$ limit), in a way that seems random (coefficients $c_k$ are deterministic, but are highly non analytic function of all parameters  including environment).
We propose a general paradigm for "macroscopic measurement devices", that produces collapse, relying on the mathematics of semi-classical analysis at large $N$: Stokes phenomenon, wall crossing and resurgence theory  (and not relying on a classical stochastic model). In this model, the Schr\"odinger's cat paradox is solved, and in fact there is no paradox.
The non-perturbative decoupling between the semi-classical  dynamics, and the Stokes homological coefficients, is sufficient to explain collapse, apparent randomness and Born's rule, without breaking any law of quantum physics.
\end{center}

\tableofcontents

\section{Introduction: the Schr\"odinger's cat paradox}

Quantum theory is one of the most accurate theory ever invented, it is the only one having reached $10^{-12}$ agreement between theory and experiments. It explains the periodic table of elements, all chemistry and nearly everything around us.
Predictions of quantum theory have been verified in millions of experiments. It can't be wrong.

However there is a big mystery, a paradox that has puzzled everyone from the founders of quantum theory to present day physicists. 
Some believe that quantum theory is incomplete, while others prefer to believe that it is our human perception of a unique physical world that is misleading.

The paradox is sometimes called the collapse phenomenon, or the measurement problem, and is best and popularly illustrated by the  Schr\"odinger's cat paradox, which we reexplain below, before proposing a paradigm to solve it.

\subsection{Some fundamental principles of quantum physics}

First let us briefly recall the principles of quantum physics (see classical textbooks for example \cite{Landau1981Quantum, Feynman1965Quantum, cohentannoudji1977quantum, susskind2014quantum, griffiths_introduction_2018,   David:2012fe} among many others):

    \begin{itemize}
        \item \textbf{Superposition principle:} physics is described by "states", states are vectors. If a state $\ket{\psi_1}$ is a possible state, and $\ket{\psi_2}$ is a possible state, then any linear combination (called superposition) $\ket\psi=a\ket{\psi_1}+b\ket{\psi_2}$ is also a possible state. The set of all possible states is a complex vector space (we shall debate below about why complex rather than real, when the algebraic completeness of $\CC$ will play a role).
        
        \item \textbf{Hilbert space, scalar product}: the space of states is equipped with a Hilbert space structure, meaning that there is a Hermitian scalar product $\braket{\psi}{\phi}$.
        In fact we shall not use this principle in our model, and we can even ask if this principle is fundamental or is a consequence, or could be weakened... see our conclusion.
        
        \item \textbf{Tensor products:} If $E_1$ is the vector space of states of a subsystem, and $E_2$ is the vector space of states of an other disjoint subsystem, then $E_1\otimes E_2$ is the vector space of the possible states of the union of the 2 systems.
        Consequently, the states of two dimension 2 systems system are 
        \bea
        && A\ket{\phi_1}\otimes \ket{\psi_1}
        + B\ket{\phi_2}\otimes \ket{\psi_1}
        + C\ket{\phi_1}\otimes \ket{\psi_2}
        + D\ket{\phi_2}\otimes \ket{\psi_2} \cr 
        &=& (A\ket{\phi_1} + B\ket{\phi_2} ) \otimes \ket{\psi_1}
        + (C\ket{\phi_1} + D\ket{\phi_2} ) \otimes \ket{\psi_2} \cr 
        &=& a \otimes \ket{\psi_1}
        + b \otimes \ket{\psi_2} \cr 
        && \text{where}  \ \ a = (A\ket{\phi_1} + B\ket{\phi_2} ) \ \ , \ \ 
        b = (C\ket{\phi_1} + D\ket{\phi_2} ).
        \eea
        This means that the \textbf{coefficients of linear combinations should be viewed as themselves states of the rest of the universe}, rather than just numbers. This remark will be important in this article especially in the case of large systems.
        In particular, a quantum state is defined only up to a global (the rest of the universe) prefactor. Mathematically, this means that states should be viewed as projective: they can be multiplied by a global constant, without changing their physical meaning.
        This also implies that coefficients are mainly \textbf{multiplicative}, and thus for large $N$ systems, the coefficients will tend to behave as power $N$, this will be important in our model below.

        \item \textbf{Linear unitary deterministic evolution:} states evolve by a linear unitary operator. Linearity means that linear superpositions are conserved.
        Determinism means that if we know the initial state and the evolution operator (the Hamiltonian), we can unequivocally predict the state at all future times.
        
        Unitarity, when applicable, means that for states with finite norm $\braket{\psi}{\psi}$, the norm is conserved in the evolution. When associated to Born's rule, the unitarity principle can be rephrased as the conservation of probabilities, or in other words the conservation of information: no information should disappear in the evolution. However, in this article we shall not need to use the conservation of norm, just the fact that evolution is linear, deterministic and doesn't loose information.
        
        \item Locality: interactions occur only at short distance (at contact). Long distance interactions are in fact mediated interactions: if 2 electrons repulse each other at distance, it is in fact because the 1st electron emits a photon, which travels at the speed of light, and then interacts with the other electron at contact.
        Locality means that if 2 subsystems are "distant", the evolution operator factorizes $U=U_1\otimes U_2$.
        This property is related to the the fact that the "rest of the universe" can be taken as an independent global factor for an isolated subsystem.
        
        \item There exists other principles, for example regarding symmetries, but that we won't need in this article to understand the paradox.
    
    \end{itemize}

\subsection{Setting for the cat}

Consider a system made of a single photon, sent towards a polarized mirror: if the photon is polarized "left", it gets reflected by the mirror, and if it is "right", it traverses the mirror unreflected. The photon can thus take 2 possible paths depending on its polarization, which we write as 2 states 
$$ \ketext{left} \quad \text{and} \quad \ketext{right} .$$

Put some detector at the end of the 2 paths. The detector moves a macroscopic pointer (visible at human scale), for example it moves a needle, or it displays digits on a computer's screen (thus moving millions of electrons and photons): the pointer displays (D) if the photon was reflected  or (A) if the photon was transmitted unreflected. 
The version of Schr\"odinger's cat, is that at the end of the reflected path, there is a vial of poison and a detector that breaks the vial if it detects a photon, so that the cat is Dead (D) if the photon was left, and Alive (A) if the photon was right.
(Schr\"odinger said: "One can even set up quite ridiculous cases. A cat is penned up in a steel chamber..."). 

If the initial state of the photon was $\ketext{left}$, the evolution will surely lead to 
\beq \label{evolD}
\ketext{left}\to \ket{D}
\eeq
and if the initial state of the photon was $\ketext{right}$, the evolution will surely lead to 
\beq \label{evolA}
\ketext{right}\to \ket{A}.
\eeq
Then, as a consequence of the linearity principle, if the initial state of the photon was a superposition $a\ketext{left}+b\ketext{left}$,  the linear evolution must give
\beq \label{evolDA}
a\ketext{left}+b\ketext{right} \to a \ket{D}+b\ket{A}.
\eeq
For microscopic systems (atoms, electrons, molecules), this linear evolution to a superposed state, is what is seen in all experiments, and with an amazing accuracy. No doubt that this is correct.

Schr\"odinger's idea by proposing this weird thought experiment, was to show how a microscopic superposition can be turned into a macroscopic one: superpositions should not exist only in the microscopic world, by the linearity principle they should be transmissible to the macroscopic world.

But no one has ever seen a linear superposition of any macroscopic objects:

\textbf{{No one has ever seen a cat in a $a \ketext{Dead}+b\ketext{Alive}$ superposed state.}}

\subsection{The Schr\"odinger's cat paradox}

The paradox is that as soon as you have \eqref{evolD} and  \eqref{evolA}, the linearity principle implies  \eqref{evolDA}.
This reasoning seems mathematically unquestionable.
But in practice it is not what is observed.

\smallskip

What do we observe in practice ?
If we repeat the same experiment many times, with the same initial state $a\ketext{left}+b\ketext{right}$ (same $a$ and  $b$ up to experimental precision), we get:
\beq \label{evolDorA}
a\ketext{left}+b\ketext{right} \to 
\begin{cases}
\text{uniquely one of} \cr 
\ \ a'\ket{D} \cr 
\text{or} \cr 
\ \ b'\ket{A}
\end{cases}.
\eeq
Sometimes we get just $\ket{D}$ (up to a global scalar factor $a'$ that can be projected out), sometimes just $\ket{A}$ (up to a global scalar factor $b'$  that can be projected out), but never a superposition. This is the \textbf{collapse}: only one state remains, the other disappears forever.
This seems to break both the linearity principle, and also the unitarity (the information of one of the states is lost).

\smallskip 

Moreover the result is \textbf{not reproducible}, starting with the same initial state may not give the same result.
The output seems \textbf{not deterministic}, it is \textbf{random}. 

Another way to state the paradox, is that quantum theory is deterministic (for example Schr\"odinger's equation), but the outcome of measurements is not. \textbf{Determinism seems broken by measuring}.

This randomness or undeterminism can be assessed by repeating the same experiment many times and recording statistics. It turns out that one observes $a'\ket{D}$ in a proportion $|a|^2/(|a|^2+|b^2|)$, and $b'\ket{A}$ in a proportion $|b|^2/(|a|^2+|b^2|)$.
This is \textbf{Born's rule}.

In fact it is not surprising that the probabilities obey Born's rule, because, By Gleason's theorem \cite{Gleasonthm}, Born's rule is the only probability law compatible with the principles of quantum physics (in particular the Hermitian scalar product: the probabilities of orthogonal states should be additive, like the square-norm).

The mystery is not about Born's rule, but about the randomness itself, about the random collapse, because it seems to break linearity, unitarity, and determinism.

Quantum theory is deterministic, but the outcomes of measurements are not, this is the "measurement problem".

\subsection{How have physicists dealt with the paradox ?}

The paradox has been there from the very beginning of quantum theory, it was debated by all the famous physicists and continues to be debated nowadays. See the famous Wheeler--Zurek's book \cite{wheeler1983quantum}, or more recent reviews like \cite{Zwirn_2016}.
Soon after the invention of quantum physics, 3 main interpretations  emerged:

\smallskip 

- the De Broglie and Bohm "\textbf{pilot wave}". This paradigm says that quantum physics describes and predicts a "probability wave", and there exists physical objects, not deterministic, whose properties are randomly distributed from these deterministic probabilities. The main issue with that approach is that, by essence, it is incomplete, it is not a theory of the physical objects, it says nothing about them. A part of the theory is missing: the part about the physical world. This is a major issue. 

- the \textbf{Copenhagen} (Bohr) interpretation: most of the time, physics obeys the laws of quantum theory, but sometime (when a measurement is performed), superposed states collapse to only one state, and all the other states are lost. In other words, physics obeys the laws of quantum theory as long as we don't measure, and the measurement temporarily breaks the quantum laws.
This paradigm is compatible with both experimental facts and our human perception of a unique outcome, but it says the theory is incomplete: the measurement process is not described by quantum theory.
Many ideas have been proposed for this possible unknown physics, Penrose suggested that collapse might be a quantum gravity effect, others suggested that at some "random ticks" some states collapse, which would explain why macroscopic objects collapse more often than microscopic objects, but doesn't explain the physics of that random collapse. Einstein criticizing this idea, said {\it "God doesn't throw dice"}.
Bell said 
{\it "Was the wavefunction of the world waiting to jump for thousands of millions of years until a single-celled living creature appeared ? ... Or did it have to wait a little longer, for some better qualified system... with a PhD ?"}

- the Everett and De Witt \textbf{many worlds} paradigm: quantum physics is complete, we should trust it to all scales including the human scale. 
The quantum state is the only physical reality, it evolves by the deterministic quantum laws, it doesn't collapse. The interpretation of the quantum state is that it is the collection of all possible measurements outcomes weighted by their probability amplitudes. 
In some sense the quantum state describes the collection of all possible histories of the universe.
But this means that \textbf{the world is not unique}. 
At all times there exists different versions of the world, with all the possibilities. Some versions can be more probable, but all are possible. In other words, there simultaneously exist many versions of you, one in which you won the lottery, one in which your grand-parents never met... 
Among the three paradigms, this is the only one in which the quantum theory is complete, it says that the issue is about our human perception of the world, not about quantum physics. 
It is totally confirmed by all experiments, but it leaves us with an uneasy disturbing feeling (why do I live in this messy version of the world, and not in the paradisiac one ?).

- beyond these 3 historical approaches, there exist several other recent approaches, either introducing new physics, or considering the interpretation through information theory or consciousness, see \cite{Zwirn_2016}.
 
- In practice: many present day physicists choose to work as follows:  "use the theory and compute as in Everett, and interpret the results as in Copenhagen". Somehow they prefer to leave the paradox to philosophy...

- Since the beginning, physicists had the intuition that the collapse should be related to "large $N$" effects, Landau and Lifschitz wrote in their textbook \cite{Landau1981Quantum} that measurement devices, due to their large size, should obey classical laws rather than quantum laws, without proposing a mechanism.

- There are many recent works, trying to propose realistic models of detectors in order to address the paradox. But to explain the collapse, they all at some point invoke Born's rule with a non-quantum classical statistical model, and they comment that this doesn't solve the paradox. 
See the pedagogical review of Allahverdyan, Balian, Nieuwenhuizen  \cite{Allahverdyan2024Teaching}.
Let us mention that the recent work of \cite{siringo2026reasonobserveschrodingerscats} claims to deduce Born's rule from Ito's stochastic equations.

\subsection{A solution to the paradox}

The goal of this article is to show a resolution of the paradox: in the next sections we shall propose a paradigm of macroscopic measurement device (detector), not breaking any laws of quantum physics, that produces an apparent collapse.
The reason of the collapse is in the the beautiful but  counter-intuitive puzzling mathematical properties of large $N$ semi-classical asymptotics, better understood by the recent mathematical discoveries in Stokes phenomenon, wall crossing phenomenon and resurgence theory.

As we shall see in section \ref{sec:flaw},
this paradigm also allows to understand where there was a flaw in the reasoning leading to the paradox. An assumption  was implicitly made, which seemed so natural that it was never questioned, but which is in fact wrong in our model. In fact, in our model, there is no paradox.

\subsection{Useful analogy: spontaneous Ising magnetization}
\label{App:Ising}

The paradigm that we are going to present in this article, can be well illustrated by the analogy with the reason why the Ising model has a spontaneaous magnetization. Let us recall how:

Consider a 1D quantum Ising model with $N$ spins ($N$ is large, typically of Avogadro's order), or equivalently a 2D classical Ising model (the 2 are mathematically isomorphic).
This system is exactly solvable, everything, and in particular the magnetization are given by exact analytic formulas, in particular the magnetization is deterministic.

In absence of an external magnetic field $B=0$, the system is perfectly symmetric. By the Curie's symmetry principle, the expectation value of the magnetization must be 0, and the state of the system should be a symmetric superposition invariant under reversing all spins.

However, below a critical temperature $T_c$, one observes (for example in numerical simulations or in physical experiments) a non-zero macroscopic magnetization $M=\pm M_0$, whose sign is randomly $+$ or $-$ (randomly means that if you repeat the experiment or numerical simulation, you don't always get the same sign, sometimes you get $+$, sometimes $-$).

In other words, the system is randomly collapsed to only one of the 2 magnetizations, the symmetry is broken, and moreover determinism is broken.

Since the Ising model is exactly solvable (by Onsager's solution), we know how to solve the paradox in this case.

The Onsager exact formula gives the partition function as the Trace of the $N^{th}$ power of the transition matrix ($2\times 2$ matrix of $\det=1$  here), which gives
\bea
Z &=& \Tr M^N = \lambda^N+\lambda^{-N} = e^{N\frac{\mu B}{k_B T}}+e^{-N\frac{\mu B}{k_B T}} ,
\eea
(where $\mu$ depends on the temperature, typically by a factor like $(1-T/T_c)^{1/8}$, which is of order $1$ if $T$ is below $T_c$ and not too close to $T_c$),
from which follows the exact formula for the magnetization
\bea
M &=& \frac{d\log Z}{dB} = \frac{N\mu}{k_B T} \ \tanh{\frac{\mu B N  }{k_B T}} = M_0 \tanh{\frac{\mu B N  }{k_B T}} .
\eea

\begin{figure}
\begin{center}
\begin{tikzpicture}[scale=1.2]

\draw[domain=-2:2,smooth,variable=\t]
  plot (\t,{tanh(\t*4)});


  \draw[gray!70, thin, ->] (-3.,0) -- (3.,0) ;
  \draw[gray!70, thin, ->] (0,-1.2) -- (0,1.2) ;
\node[above] at (3,0) {$B$};
\node[left] at (0,1.3) {$M$};

\draw[gray!70, thin, dashed] (0.35,-1.2) -- (0.35,1.2) ;
\draw[gray!70, thin, dashed] (-0.35,-1.2) -- (-0.35,1.2) ;
\node[right ] at (.35,-0.3) {$B_{\text{min}}$};

\draw[very thick] (0.75,1) -- (2,1) ;
\draw[very thick] (-0.75,-1) -- (-2,-1) ;
\node at (1.6,1.3) {$+M_0$};
\node at (-1.6,-.7) {$-M_0$};

\end{tikzpicture}
\end{center}
\label{figIsingM}
\caption{Ising model's magnetization as a function of the magnetic field. $M=0$ at $B=0$, and $M=\pm M_0$ as soon as $|B|\gg B_{\text{min}}$. Since $B_{\text{min}}$ is extremely small, in practice there is always a spontaneous magnetization $M=\pm M_0$.} 
\end{figure}
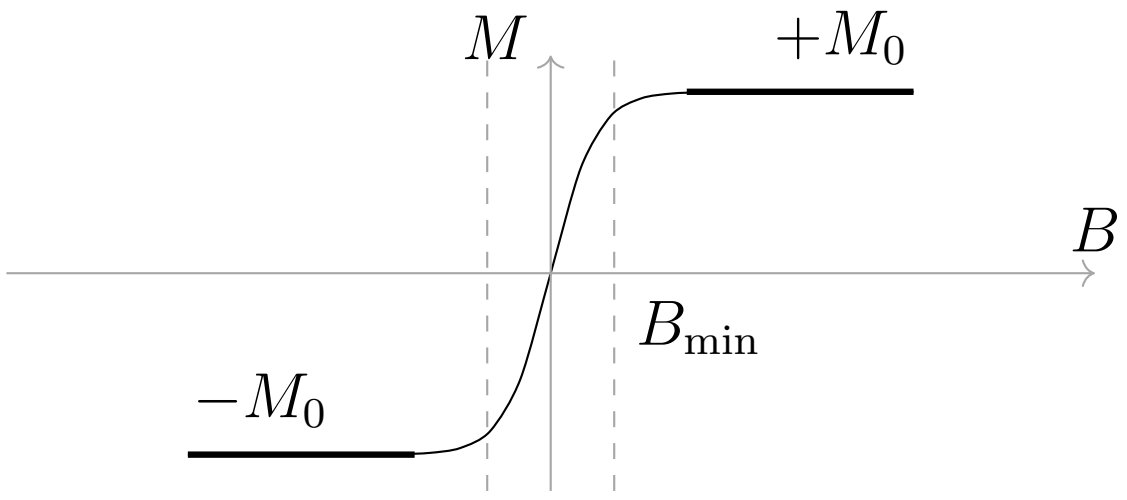

In agreement with the Curie principle, the magnetization indeed vanishes at $B=0$.
As soon as $\mu|B| N /k_B T\gg 1$, the $\tanh$ is undistinguishable from $\pm 1$, this means that a magnetization $M=\pm M_0$ appears as soon as 
\beq 
|B| \gtrsim B_{\min{}} = \frac{k_B T}{\mu N}.
\eeq 
At room temperature (or rather $T<T_c$ typically about at most a 3 digit number in degrees Kelvin), this amounts to
\beq 
B_{\min{}} \sim  \frac{450}{N} \ \text{ in Tesla}.
\eeq 
If $N$ is very large, like Avogadro's number, then $B_{\min{}}< 10^{-20}T $ which is far below any precision limit of measuring a magnetic field (usual precision about $10^{-6}T$, best precision about $10^{-10}T$) and below any attempt of shielding an ambient magnetic field.
Even in the best shielded room, there will always be a residual magnetic field of order $10^{-10}T$, which is well above $B_{\min{}}$. The  direction $+$ or $-$ of this unmeasurable residual magnetic field is unknown in practice, and can be considered random.
The Ising model thus "collapses" randomly on one of the 2 possible spontaneous magnetizations $\pm M_0$.
The collapse is due to the extreme sensitivity of the $\tanh{(NB/450)}$ function, which becomes a discontinuous step function when $N$ is large. 
The apparent randomness is due to the uncontrollable, unmeasurable (though deterministic but undeterminable) residual magnetic field\footnote{For example geologists know that the magnetization of cooled lava flows is not random, it recorded the earth's magnetic field.}.
It is reasonable to assume that the randomness of this residual magnetic field is isotropic, and thus there is exactly $50\% / 50\% $ chances to get positive/negative magnetization.

\medskip

The quantum collapse phenomenon that we describe in this article, follows the same idea: although all is deterministic, due to $e^{\pm\propto N}$ multiplicative behaviors of size $N$ systems, ambient residual uncontrollable parameters will trigger a random collapse on one of the possible outcomes, and an isotropic assumption on these uncontrollable parameters leads to Born's rule (which is $50\% / 50\% $ in this example).

\section{Detectors}



A detector is a measurement device, whose  goal is to measure a microscopic system's property, by producing a macroscopic (observable at human scale) outcome.

\medskip

Consider a microscopic "system" (an electron, a photon, a pair of electrons, some ultracold atoms ...etc ) and an observable $X$ that can take 2 values $x_1,x_2$.
In the usual formulation, the system's space of states can be decomposed as $V=V_1\oplus V_2$ of 2 orthogonal subspaces $V_1\perp V_2$, and $X$ is a Hermitian operator acting diagonaly in each $V_i$:
\beq 
X: \ \ V_1 \mapsto x_{1} V_1 \ , \ \ V_2 \mapsto x_{2} V_2 .
\eeq
Any state of the system can be decomposed as
\beq
\ket{\psi}=a\ket{1}+b\ket{2}
\eeq
where the states $\ket{i}\in V_i$ are assumed to be orthogonal and normalized.

Consider a detector $D$ that aims at measuring $X$, i.e. produce one of 2 possible outcomes $1,2$ (binary detector).
The final state of $D$ should be a pointer state $\ket{D_1}$ or $\ket{D_2}$ (to be more precise $\ket{D_1}$ and $\ket{D_2}$ can be density matrices, i.e. a statistical collection of states rather than pure states, considering them as states simplifies the discussion without changing the paradigm), and such that $\ket{D_1}$ and $\ket{D_2}$ are macroscopically separated.

\smallskip
For example:

- 1="presence" (at the detector's location), 2="absence" for detecting a particle at a certain location. A destructive detector absorbs the particle, while a non-destructive detector lets it pursue its movement in the least possible perturbed way: small loss of energy or impulsion, but as we shall see the phase will always be perturbed.

- or 1="spin-up", 2="spin-down" for a spin.

- We assume that the observable to detect is local. For example not "slit1/slit2", instead we would place a local "presence/absence" detector at slit 1 and a local "presence/absence" detector at slit 2.

- For pedagogical purpose, we described a binary detector (2 states), all is easy to generalize to more than 2 states.

- We mentioned  orthogonality $V_1\perp V_2$ to compare with the usual formalism, but in fact we shall not need it, we only need that they are suplementary subspaces.

\subsection{Axioms of a detector}

A binary detector should satisfy the following requirements (axioms):

\begin{itemize}
    \item  \textbf{Independence:} initially the detector $D$ should be in a state $\ket{D_0}$ independent of the system, and as context independent as possible (we should try to isolate it from any ambient electric or magnetic field, it should be independent of location, time, and if possible temperature, and of most environmental perturbations...). The initial state of detector+system should be factorized
$$
\ket{D_0}\otimes \ket\psi.
$$

\item \textbf{Laws of quantum physics}: the detection is an interaction, it must obey all the laws of quantum physics, in particular it must obey a deterministic linear (and unitary) evolution.
Ideally for a non-destructive detector, the interaction should be as small as possible so as to not perturb too much the object. For a destructive detector, this doesn't matter. 

\item \textbf{Locality}: the detection (as any interaction) is local. A detector detects only at contact. A detector that detects at distance, in fact is a detector that detects a mediating particle. For example one can detect an electron by emitting light, and detect a scattered photon. The detector truly detects only the photon, not the distant electron.

\item \textbf{Macroscopic}: The detector must produce a macroscopic result, observable at human scale, often called a "pointer", a state 
$\ket{D_1}$ or $\ket{D_2}$ (in fact a statistical density matrix mixture of states), and pointer states should be macroscopically distinct. 
The notion of "macroscopic" involves a  large number $N$ of degrees of freedom (like atoms or particles), typically of the Avogadro's order $\mathcal N = 6.02 \ 10^{23}$.

This requires a huge enhancement of the microscopic observable, it can't be a linear effect (a small cause would produce a small effect), it must rely on a non-linear effect, a "catastrophe". 
Typically the detector should be prepared in a metastable state, so that a small perturbation will put it out of equilibrium and make it evolve to a more stable and distant state either $\ket{D_1}$ or $\ket{D_2}$, resulting in a large change. Metastability requires fine--tuning of initial conditions, and this will be an important issue. Metastability is the key ingredient in the measurement models of \cite{Allahverdyan_2013,Allahverdyan2024Teaching,Carroll2022AddressingMeasurement}.

\item \textbf{Entangled detection of mixed states.}
If the sate is initially a linear combination $\ket\psi = a\ket{1}+b\ket{2}$, the outcome should be an {\it entangled} linear combination  
\beq
\label{eq:defdetectorentangled}
A\ket{D_1}\otimes\ket{1}+B\ket{D_2}\otimes\ket{2} .
\eeq
This contains both the possibility of collapse (if $A=0$ or $B=0$, or weak collapse if $|A|\gg |B|$ or $|B|\gg |A|$, so that one of the 2 is "invisible"), or not collapse (though never observed in practice). We don't require collapse as an axiom.

\item \textbf{Sure detection of eigenstates:} If the system is in an eigenstate   $\ket\psi=\ket{1} \in V_1$ (resp. $\ket\psi=\ket{2} \in V_2$), the outcome of the detector should be $\propto\ket{D_1}$ (resp. $\propto\ket{D_2}$), not a superposition.
In other words: if $a=0$ then $A=0$, and if $b=0$ then $B=0$.

\item \textbf{\sout{Reproducibility}:} the reproducibility axiom is that if you repeat the same experiment (approximately) with the same (approximately) initial state  $\ket{\psi}=a\ket{1}+b\ket{2}$, and the same (approximately) initial state $\ket{D_0}$ for the detector, the final state should be (approximately) the same.
Although reproducibility would be an obvious requirement for a detector in classical physics,  

{\it in quantum physics no one has ever built a detector with reproducible outcome}.

In fact if the outcome would be deterministic, this would mean that the quantum system possesses a definite classical property (a hidden variable). This is contradicted by observations (for example Aspect's experiments proved Bell's inequalities, and thus disproved the existence of hidden variables and the EPR mechanism). 
In quantum physics, nature tells us that we have to give up the detector's reproducibility axiom.
Repeating the same measurement for a system prepared in the same way, may give each time a different outcome. 
Here we just don't take reproducibility neither its negation as an axiom, we just ignore it.

Instead of the reproducibility axiom, we allow the possibility that the coefficients $A$ and $B$ may be not reproducible. But we don't exclude that they could also be reproducible (although not observed in practice).
In other words, neither randomness nor determinism of the outcomes is an axiom for us.

\item \textbf{Non-binary detector}: these axioms, restricted to binary detectors for pedagogical purpose,  are easy to generalize to detectors having more than 2 outcomes.

\end{itemize}
\medskip

What we know, is that experimental devices satisfying these axioms have been built, by millions, and they work very well. Their functioning is often very simple, it always involves a sort of metastable magnifying effect, like a photon multiplier.
And, although it is not their purpose, it turns out that all of them produce non deterministic, not reproducible random outcomes, and produce collapse.
The goal is to find a theoretical model, within the laws of quantum physics, without having to introduce any new physics.

\section{Mathematical prerequisite}

In order to understand the model presented below, it is needed to recall the beautiful and intriguing mathematics of semi-classical asymptotic approximation. 
It finds its origin in mathematics in the Lagrange approximation formula of  integrals with large exponentials, and in quantum physics it finds its roots in the famous WKB approximation \cite{Wentzel1926}. Its mathematical foundation is the "theory of resurgence" of Ecalle \cite{ecalle1981fonctions, fauvet2017resurgence, SHEN2024}, and more recently the wall crossing and homological Floer theory \cite{kontsevich2024holomorphicfloertheoryi}. 
Here we shall only present a simplified heuristic version of it.

\subsection{Integrals and path integrals}

Feynman understood  that the solution of Schr\"odinger's equation can be written as a path integral \cite{Feynman1965Quantum}.

Consider the state of a 1-dimensional system, at time $t$, formally decomposed on the basis of eigenstates of the position operator $\textrm{x}$:
\beq
\ket{\psi(t)} = \sum_{x\in \RR} \psi(x,t) \ket{x}.
\eeq
The coefficients $\psi(x,t) = \braket{x}{\psi(t)}$ constitute the wave function.
The wave function is solution of the Schr\"odinger equation
$$
\hbar^2 \psi''(x,t) -V(x) \psi(x,t) = \ii \hbar \frac{d}{dt}\psi(x,t).
$$
If we decompose in Fourier modes $\psi(x,t) = \int d\omega e^{\ii\omega t} \tilde \psi_\omega(x)$, each Fourier mode satisfies a second order differential equation
$$
\hbar^2 \td\psi_\omega''(x) = (V(x)-\hbar \omega)  \td\psi_\omega(x)
$$
which we supplement with the initial condition $\psi(x,t_0),\psi'(x,t_0)$=given, or equivalently $(\tilde \psi_\omega(0),\tilde \psi'_\omega(0))$ given for all $\omega$.

\smallskip

Instead of having to solve the Schr\"odinger differential equation, Feynman realized that $\psi(x,t)$ can be computed as a path integral
\bea
\psi(x_1,t_1) &=& \sum_{x_0\in\RR} \psi(x_0,t_0) \int_{\modsp_{(x_0,t_0),(x_1,t_1)} } \DD[\x] \  e^{\frac{\ii}{\hbar}S[\x]} \cr 
S[\x] &=& \int_{t_0}^{t_1} dt ( \frac{m}2  \dot x(t)^2 - V(x(t)) ) \cr 
\modsp_{(x_0,t_0),(x_1,t_1)} &=& \left. \RR^{[t_0,t_1]} \right|_{x(t_0)=x_0, x(t_1)=x_1}.
\eea
In other words, $\psi(x_1,t_1)$ is the sum (path integral) of all trajectories $\x=\{x(t) , \ t=t_0\to t_1\}$ starting from $x_0$ at $t=t_0$ and ending at $x_1$ at time $t_1$, weighted by $e^{\frac{\ii}{\hbar}S}$.
$S[\x]$ is a functional of the trajectory, it is called the action of the trajectory, it is the integral of the Lagrangian.
The fact that this is solution of the Schr\"odinger's equation can be derived as Schwinger-Dyson equation, i.e. integration by parts in the path integral.

The integration domain $\modsp_{(x_0,t_0),(x_1,t_1)}$ is the set of all possible trajectories, constrained at initial and final time.
We may also define the homological weighted sum of domains
\beq
\modsp_{(x_1,t_1)} = \sum_{x_0\in\RR} \psi(x_0,t_0) \modsp_{(x_0,t_0),(x_1,t_1)},
\eeq
so that 
\bea
\psi(x_1,t_1) &=&  \int_{\modsp_{(x_1,t_1)} } \DD[ \x (t)] e^{\frac{\ii}{\hbar}S[ \x ]} ,
\eea
and thus the state at time $t_1$ is
\bea
\ket{\psi(t_1)} &=&  \sum_{x_1\in \RR} \ket{x_1} \int_{\modsp_{(x_1,t_1)} } \DD[ \x (t)] e^{\frac{\ii}{\hbar}S[ \x ]},
\eea
and if we define a states-weighted sum of homologies
\beq
\modsp_{(t_1)} = \sum_{x_1}  \modsp_{(x_1,t_1)} \otimes \ket{x_1} 
\eeq 
the state at time $t_1$ is a path integral
\bea
\ket{\psi(t_1)} &=&   \int_{\modsp_{(t_1)} } \DD[ \x (t)] e^{\frac{\ii}{\hbar}S[ \x ]}.
\eea

More generally quantum mechanics, and then quantum field theory and even string theory can be defined with path integrals, this is an equivalent formulation, with a lot of geometric insight, and which is well adapted to semi-classical asymptotics. 

Roughly speaking, "a path integral" is a linear map defined on the space of possible homology classes to the space of complex numbers (wave function, i.e. coefficients of some states decomposed on a basis), or directly into the  vector spaces of states (not decomposing on a basis).

The linear map (acting by integrating the functional measure  $e^{\frac{\ii}{\hbar}S[\x]}\mathcal D[\x]$) depends on the action, i.e. on the Lagrangian of the system, it depends on the dynamics.
The study of path integrals, is then in a large part the study of the homology space: the space of linear combinations of all possible domains (ensembles of trajectories) on which the path integral can act. This part is nearly decoupled from the dynamics, it boils down to geometry, topology, homology. 

Since all these homology spaces are typically of infinite dimension, path integrals  are often not yet well defined in mathematics. 
But in many cases they can be well defined as limits of large dimensional integrals (discretization of trajectories), and there are many examples, like matrix models, Chern-Simons theory, some conformal field theories, or topological string theory where the path integral is mathematically well defined.
In general, path integrals can be defined perturbatively at small $\hbar$ as formal series, and this is precisely the semi-classical asymptotic expansion that we shall need.

Here we shall stay at heuristic level to design our model and get intuition.

\subsection{Semi-classical approximation of path integrals}

\subsubsection{Basic example: Airy}

Let us start with the prototypical example (following \cite{copson1965airy,bleistein1986asymptotic}).

Consider the Schr\"odinger equation with a linear potential, called "Airy equation":
\beq
\hbar^2 \psi''(x) = x \psi(x)
\eeq
with given initial conditions $\psi(0)=\psi_0$ and $\hbar\psi'(0)=\psi'_0$.

If $\psi_0$ and $\psi'_0$ are real, the solution will remain real for all $x$ real, but it can also be solved for $x$ complex, and $\psi(x)$ is an entire function, holomorphic for all $x\in \CC$.

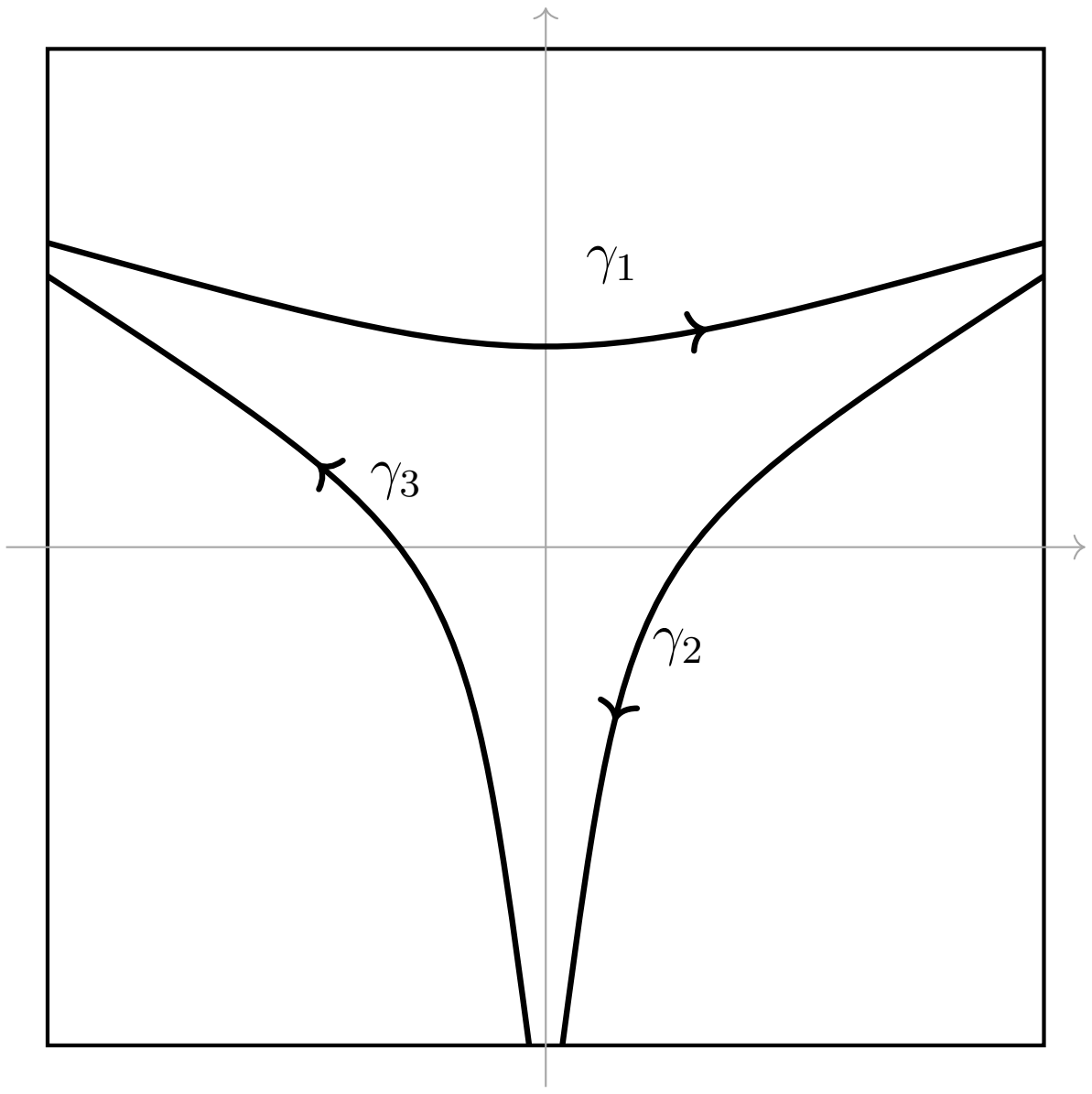
\begin{figure}
\begin{center}
\begin{tikzpicture}[scale=1.2]

  \draw[thick] (-3,-3) rectangle (3,3);

  \draw[gray!70, thin, ->] (-3.25,0) -- (3.25,0) ;
  \draw[gray!70, thin, ->] (0,-3.25) -- (0,3.25) ;

  \draw[
    very thick,
    postaction={
      decorate,
      decoration={
        markings,
        mark=at position 0.66 with {\arrow{>}}
      }
    }
  ]
  (-3,{sqrt(3)+0.1}) .. controls (0,1.) .. (3,{sqrt(3)+0.1});
    \node at (0.4,1.7) {$\gamma_1$};

  \draw[
    very thick,
    postaction={
      decorate,
      decoration={
        markings,
        mark=at position 0.66 with {\arrow{>}}
      }
    }
  ]
  (3,{sqrt(3)-0.1}) .. controls (0.5,0) .. (0.1,-3);
  \node at (0.8,-0.6) {$\gamma_2$};

  \draw[
    very thick,
    postaction={
      decorate,
      decoration={
        markings,
        mark=at position 0.66 with {\arrow{>}}
      }
    }
  ]
  (-0.1,-3) .. controls (-0.5,0) .. (-3,{sqrt(3)-0.1});
  \node at (-0.9,0.4) {$\gamma_3$};

\end{tikzpicture}
\end{center}
\label{figAirypaths}
\caption{The 3 allowed paths for Airy integral. In homology they are not independent: $\gamma_1+\gamma_2+\gamma_3=0$.}
\end{figure}

The solution can be written as the "Airy integral" (our 1-dimensional path integral)
\beq
\psi(x) = \int_\gamma e^{\frac{i}{\hbar}\left(\frac{z^3}{3}+zx \right)} dz
\eeq
where $\gamma$ must be a Jordan arc on which the integral converges. 
It must be a path going to $\infty$ in one of the three sectors where $\Re (\ii z^3)\leq 0$, i.e.
$$ \operatorname{Arg} z \in [0,\pi/3] + 2n\pi/3 .$$
Since the integrand is holomorphic, the integral is invariant under homotopic deformation, it depends only on the homotopy class of $\gamma$. There are 3 possible homotopy classes $\gamma_1$, $\gamma_2$, $\gamma_3$ going to $\infty$ at the allowed angles (see fig.~\ref{figAirypaths}).
Homology classes are linear combinations of homotopy classes, with the convention that $\int_{a\gamma+b\gamma'} = a\int_\gamma+b\int_{\gamma'}$.
In homology, $\gamma_1$, $\gamma_2$, $\gamma_3$ are not independent they are related by
$$
\gamma_1+\gamma_2+\gamma_3=0,
$$
so only 2 of them are independent. Our homology space here is of dimension 2.
Observe that $\gamma_1$ is an homotopic deformation of $\RR$: in homology $\RR = \gamma_1$.

The general solution of the Airy--Schr\"odinger equation is then
\bea
\psi(x) &=& \int_\gamma e^{\frac{i}{\hbar}\left(\frac{z^3}{3}+zx \right)} dz \cr 
\gamma &=& c_1\gamma_1 + c_2 \gamma_2 .
\eea

Computing the integral at $x=0$, we get
\bea
\psi(0) &=&  \hbar^{\frac13} 3^{-\frac16}  \Gamma(\frac13) \ \left(   c_1   +  c_2 e^{-2\ii\pi/3}  \right) \cr
%
\hbar\psi'(0) &=&  \hbar^{\frac23} 3^{\frac16}  \Gamma(\frac23) \  \left( -  c_1  + c_2 e^{-\ii\pi/3} \right) .
\eea

The homology coefficients $c_1,c_2$ thus encode the initial conditions in another way.
The map relating $c_1,c_2$ to $\psi(0),\psi'(0)$ is a bijection, and it involves transcendental numbers and non-analytic function of $\hbar$, it is quite non-trivial.
Notice also, that if $\psi(0)$ and $\psi'(0)$ are real, i.e. $\psi$ is real on $\RR$, yet $c_1,c_2$ are complex.

The function $z\mapsto S_x(z)=\frac{z^3}{3}+zx $ has 2 critical points $S_x'(z)=0$, namely 
\beq
z_\pm(x) = \pm i \sqrt{x}
\eeq
with the convention that $\sqrt{\RR_+}=\RR_+$, and we place the cut of the square root on $\RR_-$.
We define the two WKB formal series\footnote{A formal series multiplied by the exponential of a negative power, is called a transseries. The algebra of transseries is much more subtle than that of series, this is at the heart of Ecalle's resurgence theory.}  solution of the Airy differential equation:
\bea
\label{eq:defAiryWKB}
\psi_\pm(x)
&=& \frac{\sqrt{\ii\pi\hbar}}{\sqrt{z_\pm(x)}} e^{\mp \frac23 \hbar^{-1} x^{\frac32}} \left( 1+ O(\hbar) \right) \cr 
&=& \frac{\sqrt{\ii\pi\hbar}}{\sqrt{z_\pm(x)}} e^{\mp \frac23 \hbar^{-1} x^{\frac32}} \left( 1+ \sum_{n=1}^\infty A_n x^{-\frac32 n} \hbar^n \right).
\eea
The parenthesis is a formal series of $\hbar$, whose coefficients are algebraic functions of $x$ (they are powers of $x^{-3/2}$).
This is a divergent formal series whose coefficients grow factorially: $A_n \sim n! (4/3)^n $. 
Since the series is divergent it may seem that \eqref{eq:defAiryWKB} is not a good assymptotic approximation, but the whole purpose of the Ecalle's theory of resurgence \cite{ecalle1981fonctions,fauvet2017resurgence,SHEN2024} is to control the approximation, and give a precise meaning to divergent series. We shall not need to dive into resurgence theory, instead  we shall just admit   that this is an actual asymptotic of the Airy integral.
But it is so, only for some specific choices of $\gamma$.

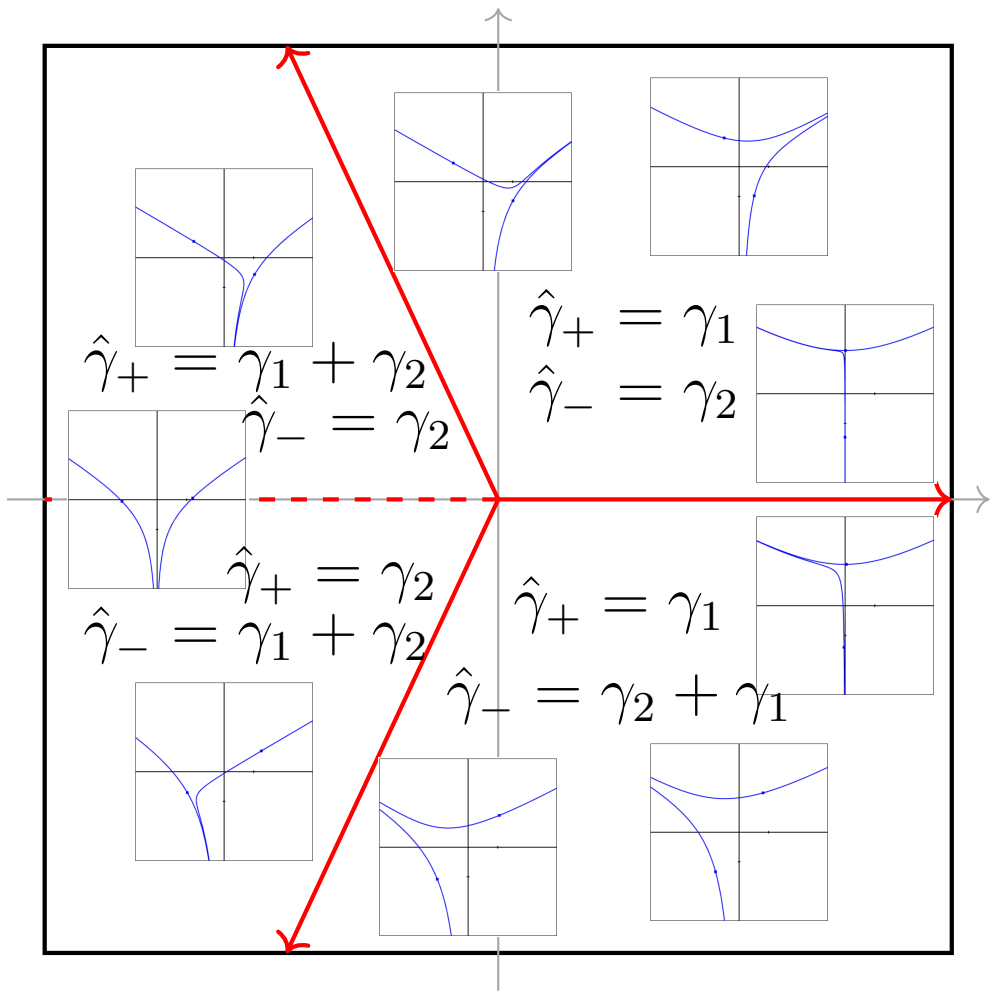
\begin{figure}

\begin{center}
\begin{tikzpicture}

  \draw[thick] (-3,-3) rectangle (3,3);

  \def\r{1.2cm}
  \draw[gray!70, thin, ->] (-3.25,0) -- (3.25,0) ;
  \draw[gray!70, thin, ->] (0,-3.25) -- (0,3.25) ;

  \draw[red, thick, ->] (0,0) -- (3.,0) ;
  \draw[red, thick, ->] (0,0) -- (-1.4,3.) ;
  \draw[red, thick, ->] (0,0) -- (-1.4,-3.) ;

  \draw[red, thick, dashed] (0,0) -- (-3.,0) ;

  \node[anchor=south , inner sep=0] (img0) at (2.3,0.1)
    {\includegraphics[width=\r]{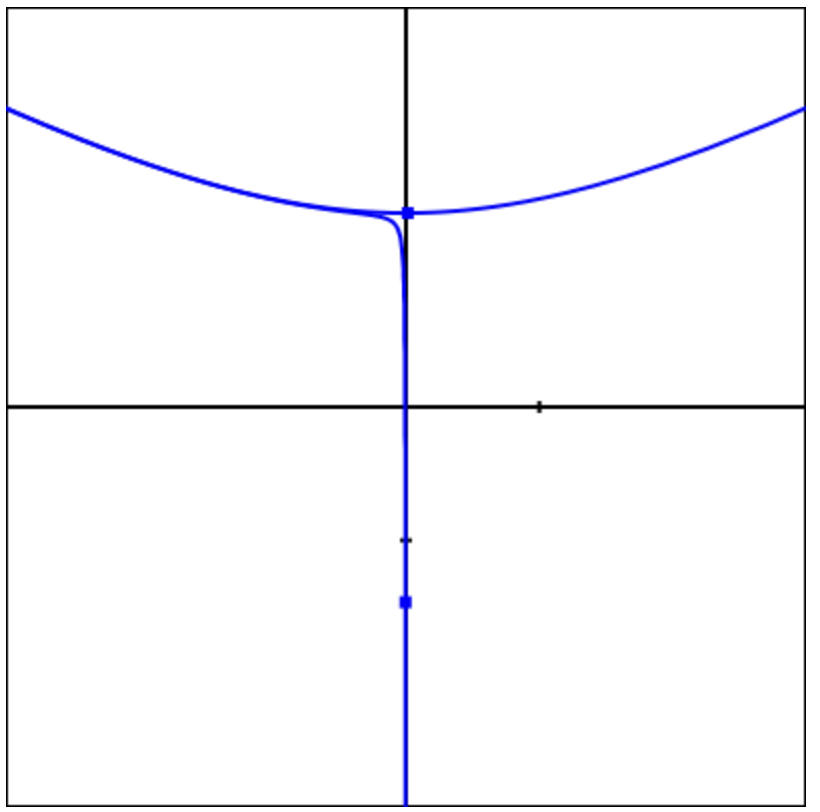}};

  \node[inner sep=0] (img2) at (1.6,2.2)
    {\includegraphics[width=\r]{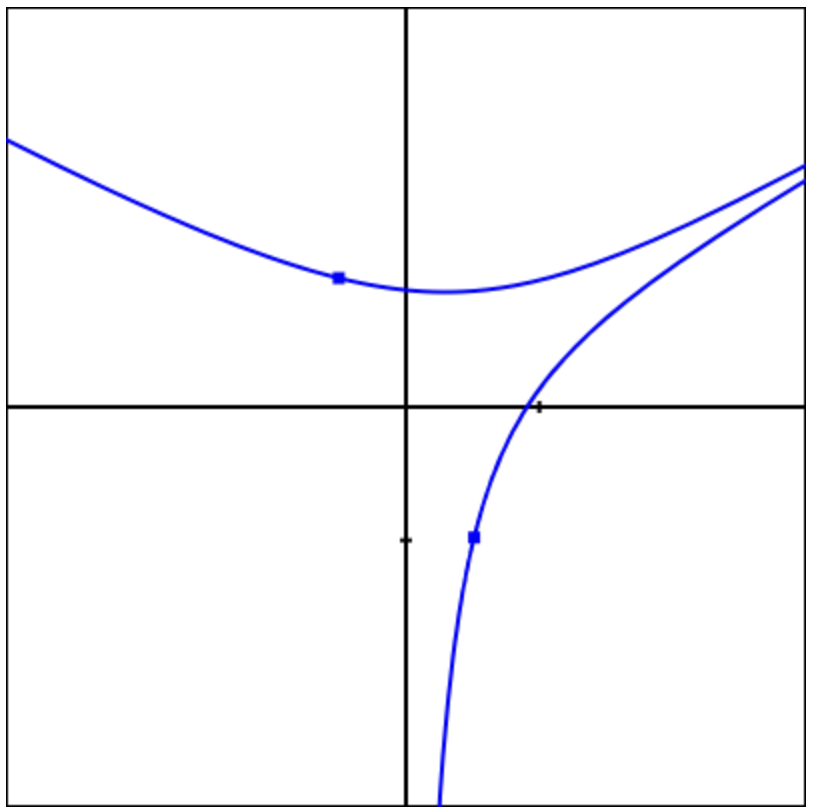}};

  \node[anchor=south west, inner sep=0] (img3) at (-0.7,1.5)
    {\includegraphics[width=\r]{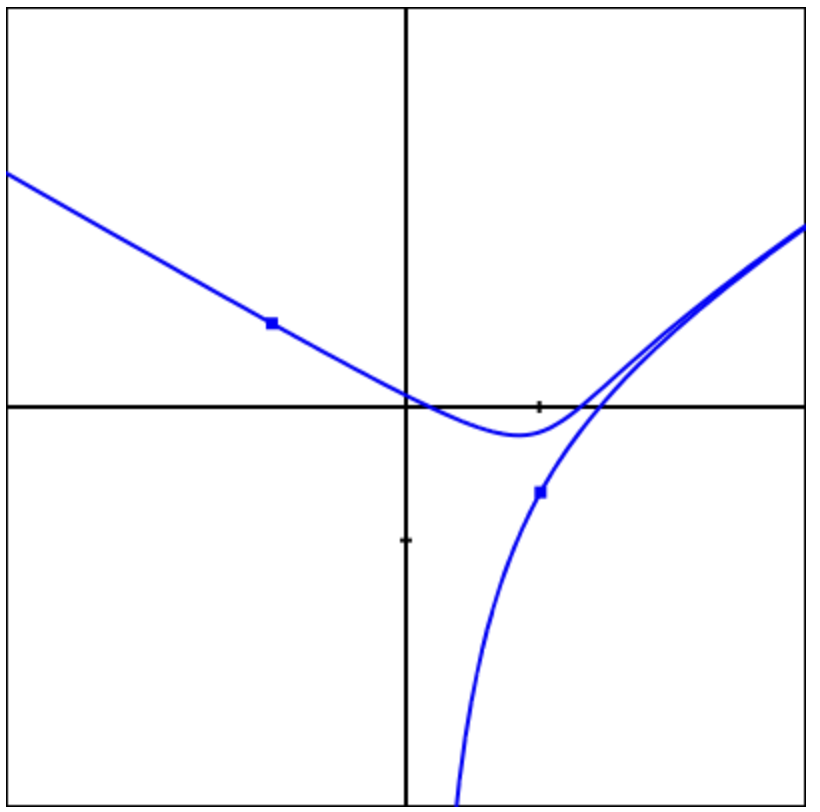}};

  \node[anchor=east, inner sep=0] (img4) at (-1.2,1.6)
    {\includegraphics[width=\r]{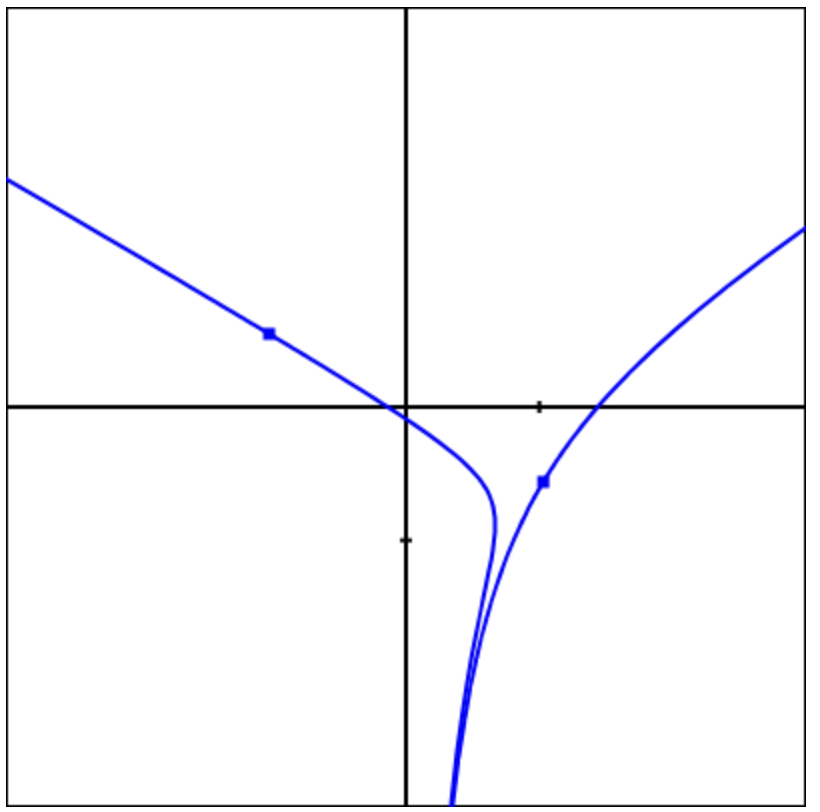}};

  \node[ inner sep=0] (img5) at (-2.25,0.)
    {\includegraphics[width=\r]{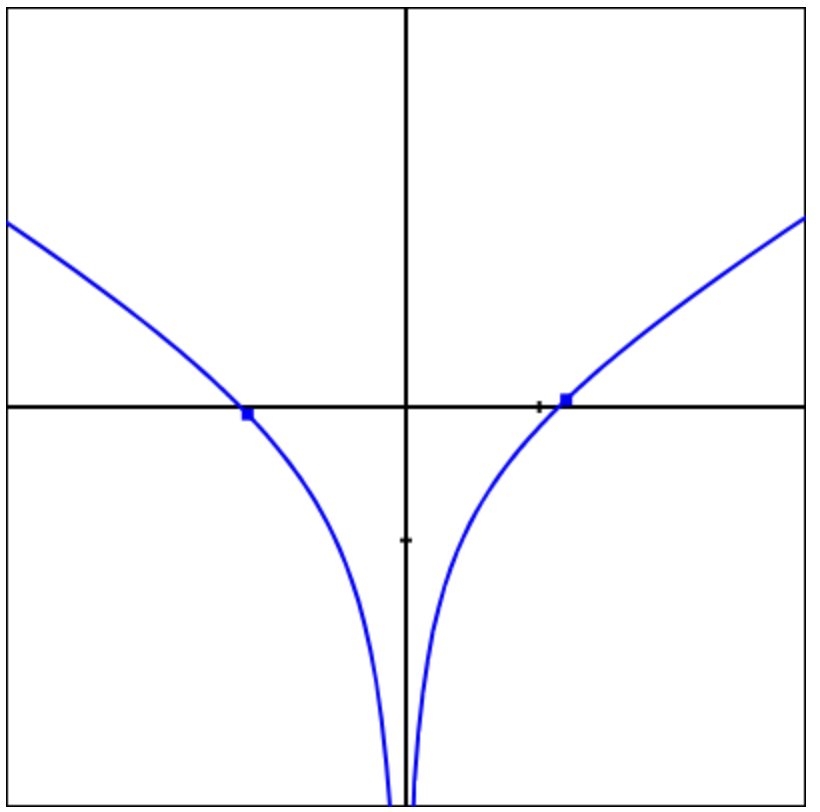}};

  \node[anchor=north east, inner sep=0] (img6) at (-1.2,-1.2)
    {\includegraphics[width=\r]{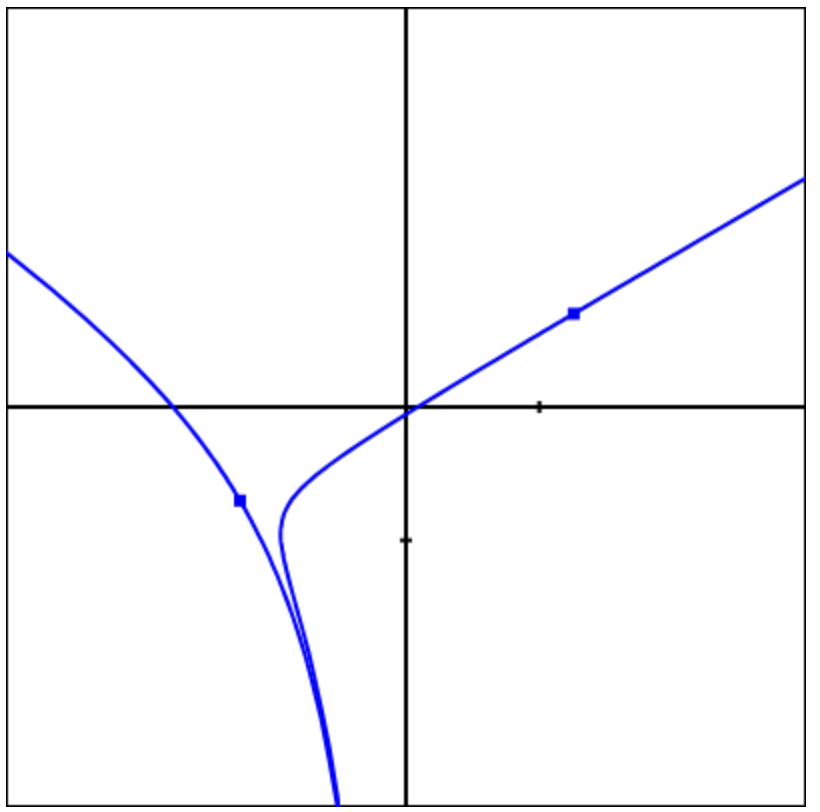}};

  \node[anchor= west, inner sep=0] (img7) at (-0.8,-2.3)
    {\includegraphics[width=\r]{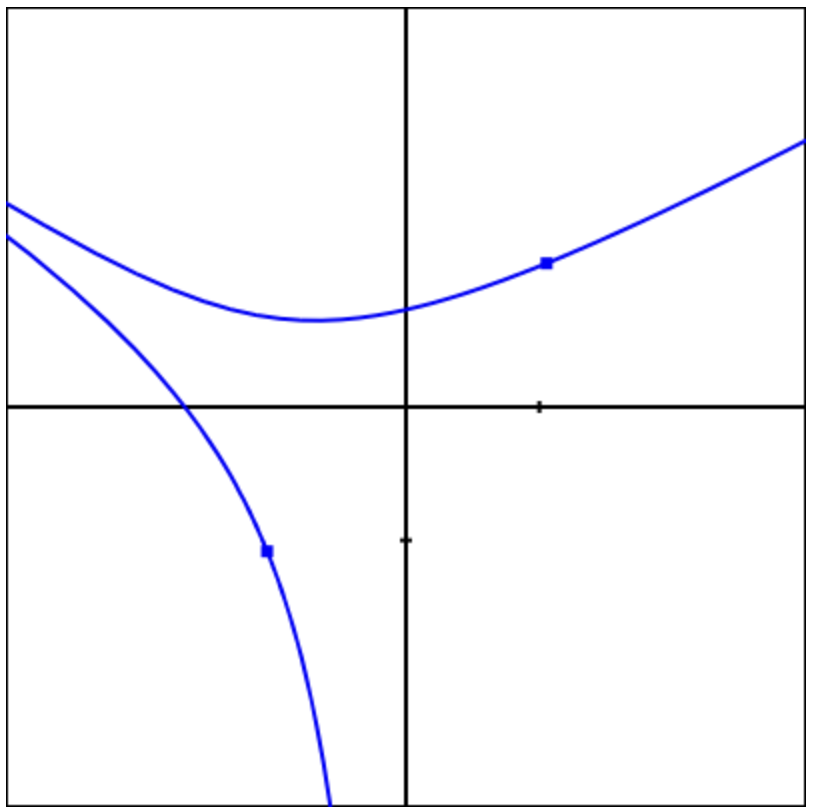}};

  \node[ inner sep=0] (img8) at (1.6,-2.2)
    {\includegraphics[width=\r]{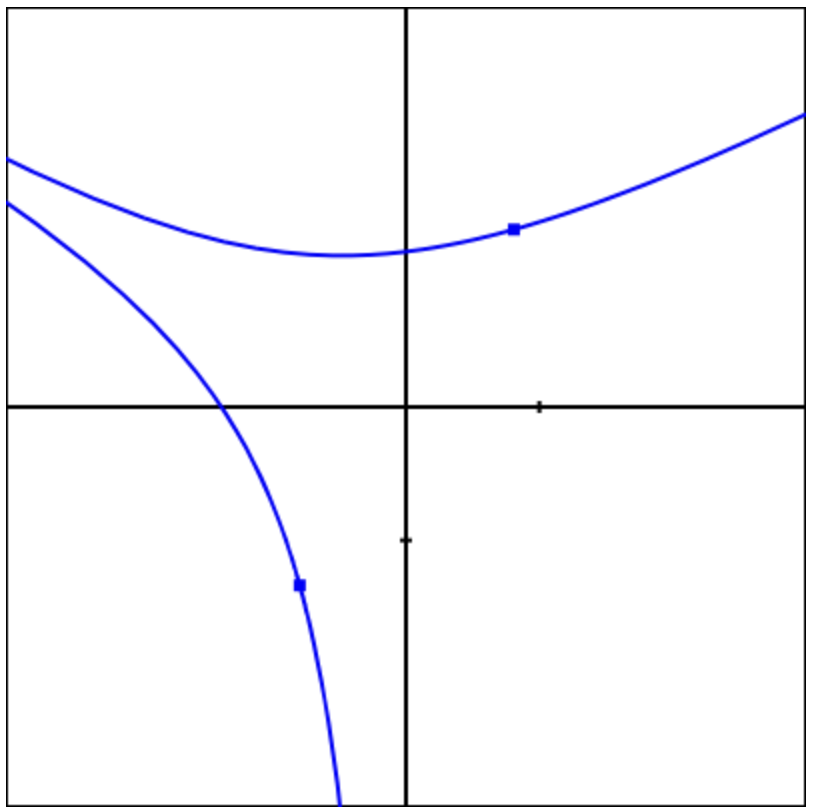}};

  \node[anchor=north, inner sep=0] (img9) at (2.3,-0.1)
    {\includegraphics[width=\r]{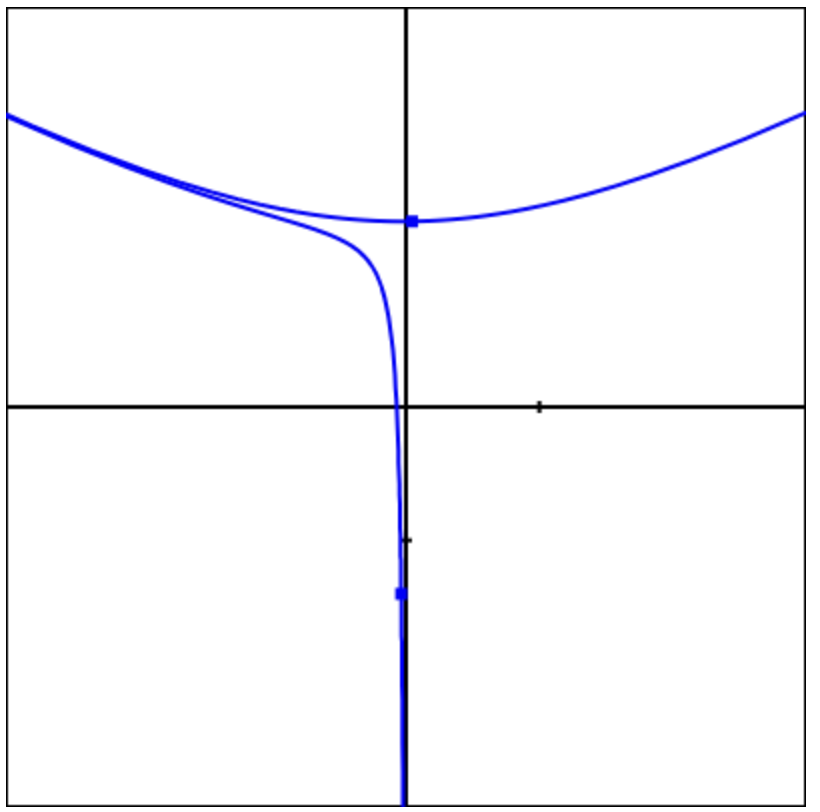}};

    \node at (.9,1.2) {$\hat\gamma_+ = \gamma_1$};
    \node at (.9,0.7) {$\hat\gamma_- = \gamma_2$};

    \node at (.8,-.7) {$\hat\gamma_+ = \gamma_1$};
    \node at (.8,-1.3) {$\hat\gamma_- = \gamma_2+\gamma_1$};

    \node at (-1.6,.9) {$\hat\gamma_+ = \gamma_1+\gamma_2$};
    \node at (-1.,.5) {$\hat\gamma_- = \gamma_2$};

    \node at (-1.1,-.5) {$\hat\gamma_+ = \gamma_2$};
    \node at (-1.6,-.9) {$\hat\gamma_- = \gamma_1+\gamma_2$};

\end{tikzpicture}
\caption{The steepest descent paths for various locations of $x$. Observe that the homotopy classes change discontinuously when $x$ crosses a Stokes line (the 3 rays of angle $0,2\pi/3,-2\pi/3$).
Moreover, because we choose the change of sign of the squareroot on $\RR_-$, $\hat\gamma_+$ and $\hat\gamma_-$ are exchanged when $x$ crosses $\RR_-$.}
\label{fig:Airyhomology}
\end{center}
\end{figure}

For generic values of $x\in \CC^*$, through each critical point, there is a unique steepest descent path, going through the critical point, on which the phase of the integrand $e^{\frac{\ii}{\hbar}S_x(z)}$ is constant, and the norm decreases away from the critical point:
\bea
\hat\gamma_\pm &=& \text{connected component of } \{z \ | \ 
\Re S_x(z) = \Re S_x(z_\pm(x)) , \ 
\Im S_x(z) \geq \Im S_x(z_\pm(x)) \} \cr 
&& \quad \text{ passing through }z_\pm(x).
\eea
Notice that $\hat\gamma_\pm$  depends on $x$.
Since it goes to $\infty$ in allowed angles, its homology class is a linear combination of $\gamma_1$ and $\gamma_2$:
\beq
\hat\gamma_\pm(x) = \hat c_{\pm,1}(x) \gamma_1 + \hat c_{\pm,2}(x) \gamma_2
\eeq
whose coefficients $\hat c_{\pm,i}(x)$ are integer and piecewise constant in $x$.
See fig.~\ref{fig:Airyhomology}.

The lines on which the coefficients $\hat c_{\pm,i}(x)$ are discontinuous are called \textbf{Stokes lines}, they are lines where 2 steepest descent paths may intersect, therefore they are lines of equation
$$
\text{Stokes lines:} \qquad \ \  \Re(S_x(z_+(x)))=\Re(S_x(z_-(x))),
$$
here they are the half-lines  $\operatorname{Arg}(x) = $ $0,2\pi/3,-2\pi/3$.

The steepest descent paths are those for which the asymptotic expansion is precisely the formal WKB solution\footnote{Since on a steepest descent path the exponential has a constant phase, the integral reduces to a real integral, and the asymptotic formula is Laplace's approximation theorem.}:
\beq
\int_{\hat\gamma_\pm(x)} e^{\frac{\ii}{\hbar}S_x(z)} dz \sim \psi_\pm(x).
\eeq 
Eventually, combining the piecewise behaviors of the coefficients and the formal asymptotics, one has the following asymptotic expression for $\psi(x)$:
\bea
\psi(x) &=& c_1 \psi_-(x) + c_2 \psi_+(x) \quad \text{ if } \operatorname{Arg}(x) \in ]0,2\pi/3[ \cr 
 &=& (c_1-c_2) \psi_-(x) + c_2 \psi_+(x) \quad \text{ if } \operatorname{Arg}(x) \in ]-2\pi/3,0[ \cr 
 &=& (c_1-c_2) \psi_-(x) + c_1 \psi_+(x) \quad \text{ if } \operatorname{Arg}(x) \in ]-\pi,-2\pi/3[ \cr 
 &=& c_1 \psi_-(x) + (c_2-c_1) \psi_+(x) \quad \text{ if } \operatorname{Arg}(x) \in ]2\pi/3,\pi] .
\eea
In all cases we have
\bea\label{eq:semiclaccAiryexpl}
\psi(x) &=& c_+(x) \psi_+(x) + c_-(x) \psi_-(x)
\eea
where the semi-classical homology  coefficients $c_\pm(x)$ are piecewise constant functions of $x$, and related to the initial conditions $\psi(0),\psi'(0)$ by a map with transcendental complex coefficients, and discontinuous across Stokes lines.

Although it is usual to call it semi-classical approximation,  \eqref{eq:semiclaccAiryexpl} is not an "approximation", it is an exact formula, where  $\psi_\pm(x)$ are the resummed WKB series. It is a mere rewritting of the initial integral in the basis of steepest descent paths. 
It is sometimes called "exact semi-classical formula".
Its property is of course that when $\hbar$ is small, this is also a good asymptotic formula.

When $\hbar$ is very small, due to the exponential of $1/\hbar$, for generic values of $x$ one of $\psi_+$ or $\psi_-$ is exponentially larger than the other. 
It is only for non-generic values of $x$ that the  two exponentials can be of the same order of magnitude:
\bea
&& |\psi_-(x)| \gg |\psi_-(x)| \text{ if } \operatorname{Arg}(x) \in ]-\pi/3,\pi/3[ \cr 
&& |\psi_+(x)| \gg |\psi_-(x)| \text{ if } \operatorname{Arg}(x) \in ]\pi/3,\pi[ \cr 
&& |\psi_+(x)| \gg |\psi_-(x)| \text{ if } \operatorname{Arg}(x) \in ]-\pi,-\pi/3[ \cr 
&& \cr
&& |\psi_+(x)| \simeq |\psi_-(x)| \text{ if } \operatorname{Arg}(x) \text{ is close to } \pi/3 \text{ or } -\pi/3  \text{ or } \pi . 
\eea
If $x$ is not close to one of the 3 rays (called anti-Stokes lines) of angles $-\pi/3,\pi/3,\pi$, only one exponential dominates.
We have "collapse".
The only possibility to avoid collapse, is to take $x$ close to an Anti-Stokes line, and also that both $c_+(x)$ and $c_-(x)$ are non-zero.

\medskip

$\bullet$ The lessons to retain from this simple example are:

- instead of encoding $\psi(x)$ by the Schr\"odinger equation (a Hamiltonian) and initial conditions $\psi(0),\psi'(0)$, it is equivalent and more convenient in the small $\hbar$ asymptotic  regime, to encode $\psi(x)$ by an action $S_x(z)$, its critical points $z_\pm(x)$, steepest descent paths $\hat\gamma_\pm(x)$, formal WKB solutions $\psi_\pm$, and parametrize the initial conditions by the semi-classical homology coefficients $c_\pm(x)$.

- the semi-classical homology coefficients are very non-trivial functions of $x$ and $\hbar$ (which are the only parameters here), they are not analytic, they have discontinuities, and involve complex transcendental coefficients.

- even if we started from a real solution, the semi-classical homology coefficients may be complex.

- for generic $x$, one of the two exponentials dominates, the other is invisible. The system collapses to its largest term.
It is as if, up to a common prefactor, we could replace the complicated $c_+(x),c_-(x)$ by $0$ (for the smallest) and $1$ (for the largest). It is an "on/off" effect.

- collapse can be avoided only by fine-tuning to a narrow region of parameters.

- Since they are projectively equivalent to $(0,1)$, the semi-classical homology coefficients are invisible in the asymptotic limit. 
The coefficients $c_+,c_-$ and their ratio $|c_+/c_-|$ are fundamentally non-perturbative.
If you know the numerical value (this means with a certain number of digits numerical precision) of $\psi(x)$, $\psi_+(x)$ and $\psi_-(x)$ up to a scalar factor, it is numerically impossible to extract the value of $c_+/c_-$, it would require an immense unreachable precision of order $e^{-\propto 1/\hbar}$.

- Moreover the homology coefficients are discontinuous across Stokes lines, they have sudden jumps of order 1. This implies that they are extremely sensitive to $x$ being on one side or the other side of a Stokes line.
Controlling the semi-classical homology coefficients when $x$ is close to a Stokes line, would require an immense fine--tuning.

\medskip

So far, from this simple model, we have seen that semi-classical asymptotics at $\hbar\to 0$ have some fascinating features that evoke the idea of collapse: generically only one state is dominant, the other is exponentially damped, superposition is destroyed. 

Things will become even more interesting when in addition to $\hbar\to 0$, we also have large $N$ degrees of freedom.

\subsubsection{Generalization to path integrals and large $N$ }

The same asymptotic method works for higher dimensions, and also path integrals. This is currently under development in mathematics, see   \cite{kontsevich2024holomorphicfloertheoryi}. It has already be made rigorous in many settings like random matrices and some topological string theories. Here let us take it heuristically.

Consider  a path integral of $N$ 1-dimensional particles, evolving on the real axis, from time $t_0$ to $t_1$, and with given boundary conditions (initial and/or final positions and/or velocities, or domain restrictions).
\bea
\psi = \int_{(\RR^{[t_0,t_1]})^N|_{\text bnd. cond.}} e^{\frac{\ii}{\hbar}S[\x]} \ \prod_{i=1}^N \DD[x_i(t)] \ .
\eea
The integration domain is $\RR$ for each $x_i(t)$, and to the power $[t_0,t_1]$ for the time dependence, and restricted by boundary conditions.

A time independent analogue (e.g. if a stationary regime is reached) would be an $N$-dimensional integral
\bea
\psi = \int_{\RR^N} \ e^{\frac{\ii}{\hbar}S[\x]} \ \prod_{i=1}^N dx_i \ .
\eea

We assume that the action $S[\x]$ is analytic in all the variables, at least on a neighborhood of the integration domain. 
If it were not, we would use the Schwartz principle that $\bar x_i(t)=x_i(t)$ when $x_i(t)\in\RR$, to eliminate all $\bar x_i(t)$ dependence.
In other words we complexify the $N\times [t_0,t_1]$ variables, we regard them in $\CC$ rather than in $\RR$.

The integral of an analytic form being invariant under homotopic deformations of the integration domain, we may rewrite the partition function as
\bea
\psi_{\mathcal M} = \int_{\mathcal M} e^{\frac{\ii}{\hbar}S[\x]} \  \DD[\x] \ .
\eea
where $\mathcal M$ is a half-dimensional Lagrangian submanifold of $\mathcal M^\CC = (\CC^{[t_0,t_1]})^N$ homotopically equivalent to the initial integration domain,  
and more generally, we may consider $\mathcal M$ to be any homology class (linear combinations of homotopy classes) of Lagrangian submanifolds.

In order to be admissible, the imaginary part of the action should be non-decreasing at $\infty$, it should also avoid the singularities of the action, and moreover there may be boundary conditions imposed, so that the admissible Lagrangian submanifolds can have a rather non-trivial topology.

The space of all admissible homology classes on which the integral can be performed, is then called the homology space, it is a complex vector space. Its dimension depends on the singularities of the action and its behavior at $\infty$ and on the constraints, it is of topological nature.
For example in the Airy case, the dimension was 2, because there were 3 forbidden sectors near $\infty$.

Eventually we have complexified all variables and ignored that they were real, and we have allowed to consider other integration domains and their homological linear combinations.
The linear superposition principle of quantum physics requires that we should allow any complex linear combination of homology classes,
and in fact \textbf{the homology space should be viewed as the space of states}.

The homology class is a way to encode the boundary conditions (initial/final conditions, constraints), and thus to parametrize all possible solutions of the quantum equations of motion (higher dimensional generalization of Schr\"odinger equation).
The dynamics is encoded in $S[\x]$ and the homology data $\mathcal M$ parametrizes solutions, or equivalently parametrizes states.

Let us remark that a homology class $\mathcal M$ is real if globally $\overline{\mathcal M}=\mathcal M$. For example in the Airy case, $\gamma_1$ is real and $\ii(\gamma_2-\gamma_3)=\ii\gamma_1+2\ii\gamma_2$ is real.

So far, there is no preferred basis in the homology space, and one is free to choose any basis.
In a system with $N$ degrees of freedom, a natural choice is the tensor product basis: if $\gamma_1,\dots,\gamma_d$ form the basis of homologies for $N=1$, then a basis for $N$ is
\bea
\Gamma_{k_1,\dots,k_N} = \gamma_{k_1}\otimes \dots \otimes \gamma_{k_n}.
\eea
If moreover the degrees of freedom are symmetric, it is better to choose a symmetrized basis: 
\beq \label{def:symbasis0}
\Gamma^{\text{Sym}}_{k_1,\dots,k_N} = \frac{1}{\prod_k n_k!} \sum_{\sigma \in \mathfrak S_N} ((-1)^\sigma )^f \  \ \gamma_{k_{\sigma(1)}} \otimes \gamma_{k_{\sigma(2)}} \otimes \dots \otimes \gamma_{k_{\sigma(N)}}.
\eeq
where $f=0$ for bosons and $f=1$ for fermions, 
and $n_k = \#\{i \ | \ k_i=k\}$.



\subsubsection{The semi-classical approximation} 

The semi-classical limit is usually defined as a limit where $\hbar$ can be assumed very small. More generally it can be any limit where the phase of $e^{\frac{\ii}{\hbar}S[\x]}$  has fast oscillations.

It turns out that in the semi-classical regime, there is a preferred homology basis, nearly unique, constructed from the configurations $\x$ of stationary phase.

The procedure consists in the following steps:

1) find all critical trajectories $\X_k(t)$, those of stationary action, i.e. $\nabla S[\X_k]=0$. There can be a large number (possibly infinite) of these, labeled by an index $k\in K$.
A stationary action configuration is a solution of classical equations of motion.
By "all" critical trajectories, we mean also the complex solutions, not only the real ones, and whose interpretation as classical trajectories is not  intuitive. But it is only with the complex solutions that we may expect to have found "all" the solutions. This is where $\CC$ is required as the algebraic closure of $\RR$.

2) For each critical trajectory $\X_k$, find the Lefschetz thimble through $\X_k$. This is the higher dimension generalization of steepest descent path:  the connected component passing through $\X_k$ of a manifold on which the phase $e^{\frac{\ii}{\hbar}S[\x]}$ is constant and the norm decreases away from $\X_k$:
\bea
\mathcal M_{\X_k} 
&=& \text{conn. comp. of }
\{ \x\in (\CC^N)^{[t_0,t_1]} \ | \ \Re S[\x]=\Re S[\X_k] \ \& \ \Im S[\x]\geq \Im S[\X_k] \} \cr 
&& \text{  containing } \X_k.
\eea

3) It turns out that the thimbles form a basis of the homology space, therefore we decompose our initial integration domain $\mathcal M$ on that basis:
\beq
\mathcal M = \sum_{k\in K} C_k \mathcal M_{\X_k}.
\eeq
Notice that even if $\mathcal M$ was a real manifold, and $S[\x]$ a real function on $\mathcal M$, then generically, the $\mathcal M_{\X_k}$ need not be real manifolds, they can be complex.
We can't do semi-classical approximation by staying real, we have to use complex numbers.


4) Remark: since a basis of homology classes in a product (like $\CC^N$) can be obtained as the basis of tensor products of homology classes of 1-dimensional paths, at large $N$ the homology coefficients $C_k$ will tend to  scale like $C_k \sim c_k^{N}$ with $c_k=O(1)$.

5) For each $k\in K$, we find the semi-classical formal series approximation of $\psi_{\mathcal M_{X_k}}$ by writting $\x=\X_k+\sqrt{\hbar}\ \delta \x$ and expanding as a formal series in power of $\hbar$. The integral is then to leading order the integral of the exponential of a quadratic function of $\delta \x$ times a formal series of $\hbar$ whose coefficients are polynomials of $\delta \x$. To each power of $\hbar$ we have a polynomial moment of a Gaussian integral, which is computed by Wick's theorem.
In other words, this is Feynman's diagrammatic method.
We get:
\bea
\psi_{\mathcal M_{\X_k}}
\sim e^{\frac{\ii}{\hbar}S[\X_k]} \times  \text{formal series of }\hbar .
\eea
As in the Airy case, these are divergent series (that resurgence theory can control\footnote{We make an assumption here: that Feynman graph series of our quantum theory are resurgent. This has been proved for many theories (Schroedinger in 1 or low dimension, some topological strings, some CFT, random matrices..., but remains an open conjecture for QCD for example. However, admitting this resurgence conjecture is very reasonable.}), and this asymptotic applies only if the path-integration domain is precisely the thimble $\mathcal M_{\X_k}$.

6) this leads to the exact semi-classical formula
\bea
\psi_{\mathcal M} \sim \sum_{k\in K} C_k \  e^{\frac{\ii}{\hbar}S[\X_k]} \times  \text{formal series of }\hbar.
\eea 
If we have taken the sum over all complex critical trajectories, this semi-classical formula is in fact not an approximation, it is exact.
It is a mere rewriting of the initial functional integral in the preferred basis, and in the preferred basis, the integrals can be performed with Wick's theorem and resurgence resummation, and to leading order they are sums of exponentials, weighted by the homology coefficients $C_k$.

7) Stokes lines, are rather Stokes walls (higher dimension generalisation), also called \textbf{walls} of marginal stability \cite{kontsevich2008stability}.
They are defined as the values of the parameters for wich there exist at least 2 critical trajectories $\X_k(t),\X_{k'}(t)$, with the same $\Re S[\X_k] = \Re S[\X_{k'}]$.
(Anti-Stokes lines correspond to coinciding imaginary parts, they won't play much role here.)
The homology coefficients $C_k$ are discontinuous across walls, their jumps are described by the Kontsevich-Soibelman wall crossing formula \cite{kontsevich2008stability}.

8) Let us make the following remark: this procedure of finding the thimbles is well defined, but it is only theoretical, it is unfeasible in practice, the thimbles are large or infinite dimensional manifolds very complicated, and their exact shape and locus in the configuration space can depend discontinuously on all the parameters of the action, so they can be extremely sensitive to very small deformations.  Thimbles exist theoretically, but actually computing them is often undoable in practice.

\subsubsection{Semi-classical approximation at large $N$  }

If we had $N$ finite (like for the Airy example), we would have a sum of exponentials of $1/\hbar$ terms, and the sum would be dominated by those whose $\Im S[\X_{k}]$ is minimal. The collapse (the fact that generically only one exponential dominates) would be due to the action.

However, in the large $N$ case, the dominance does not necessarily come from the action, in particular if the action of critical trajectories is real, none is dominant. Instead  it may come from the fact that $C_k$ typically scales like
$C_k \sim c_k^{N}$:
\bea
\psi_{\mathcal M} \sim \sum_{k\in K} c_k^{N} \  e^{\frac{\ii}{\hbar}S[\X_k]} \times  \text{formal series of }\hbar.
\eea 
If the actions $S[\X_k]$ are real (this is often the case), the terms that dominate the sum are  those of largest $|c_k|$,  the others being damped by exponentials  $e^{-\propto N}$.
At large $N$, the collapse is due to the homology coefficients, not to the action.

Consider a situation where the parameters of the action $S$ have been fine-tuned so that we are exactly (up to experimental precision) on a wall of marginal stability, i.e. there exist $k\neq k'$ whose action is the same $S[\X_k]=S[\X_{k'}]$ and real, and assume that they are the only ones with non-zero weights $c_k,c_{k'}\neq 0$.
We would have
\bea
\psi_{\mathcal M} \sim  c_k^N  e^{\frac{\ii}{\hbar}S[\X_k]}  + c_{k'}^N  e^{\frac{\ii}{\hbar}S[\X_{k'}]}  \sim e^{\frac{\ii}{\hbar}S[\X_k]} \left( c_k^N + c_{k'}^N \right),
\eea 
and as a state
\bea
\ket{\psi_{\mathcal M}} \sim  c_k^N  e^{\frac{\ii}{\hbar}S[\X_k]} \ket{\X_k}  + c_{k'}^N  e^{\frac{\ii}{\hbar}S[\X_{k'}]} \ket{\X_{k'}} \sim e^{\frac{\ii}{\hbar}S[\X_k]} \left( c_k^N \ket{\X_{k}}+ c_{k'}^N \ket{\X_{k'}}\right),
\eea 
where $c_k$ and $c_{k'}$ are of order $O(1)$.

The one with the largest norm dominates. Up to multiplying $\psi_{\mathcal M}$ by a global prefactor, it is as if the largest $|c_k|$ can be replaced by 1, and the smallest by 0.
This is an "on/off" behavior.
This is also what we interpret as a collapse: only the term with the largest $|c_k|$ survives and it can be replaced by 1, and the other by 0:

- if $|c_k|>|c_{k'}|$ the system collapses to the semi-classical state $\ket{\X_k}$

- if $|c_{k'}|>|c_{k}|$ the system collapses to the semi-classical state $\ket{\X_{k'}}$.

- $c_k$ and $c_{k'}$ are complicated complex transcendental functions of the initial conditions of the motions, and moreover  discontinuous functions of the parameters, they jump by $O(1)$ as the parameters cross walls. It is practically impossible to know them or to choose them. Close to a Stokes wall, they are extremely sensitive to any modification of the parameters.
Moreover they can't be recovered numerically from $\psi$, this would involve a precision of order $e^{-\propto N}$, which is undoable in practice: 
This is why they can be  considered random.
This is the same phenomenon as the Ising spontaneous magnetization of section~\ref{App:Ising}.

In this simple mathematical model, there is a collapse phenomenon, and which is random in the sense that it is uncontrollable and unpredictible, due to extreme sensitivity to initial conditions and parameters precision, and the impossibility to know up to experimental precision, if the parameters were on one side of the wall or the other. 
Moreover, this apparent randomness, is due to the homology part, not to the action, it is independent of the dynamics, it is purely geometric, it is related to how the moduli space of homology classes is decomposed into cells separated by walls.

$\bullet$ {Hypersensitivity to parameters:}
There are many known examples where detailed computations have been performed.
For example, in the so called Hofstadters butterfly \cite{Butterfly}, the  thimbles and the geometry of Stokes lines depend on whether a parameter (the flux) is rational or irrational: Thimbles make periodic orbits when the flux is rational, and dense non-periodic orbits if irrational. Their homotopy class jump at all rationals, i.e. are discontinuous almost everywhere. 

\section{Model of measurement}

\subsection{The object to be measured}

The object that we wish to measure is called the "\textbf{system}".
For our pedagogical example, we consider here a 2 states  system.

It can be a Qbit whose quantity we wish to measure is the spin $s=s_z=\pm 1$, or alternatively, for an electron detector, the quantity we wish to measure is the presence $s=+1$ or absence $s=-1$ of the electron, or we may consider  any other 2-states system, whose states are labeled $s=\pm 1$.

The classical configuration space is made of 2 points $s=\pm 1$, it is  0-dimensional. 
The 2 possible trajectories  are $s(t)=$ constant.
The homology space for functional integration is thus 2-dimensional, it is generated by the thimbles $\mathcal M^\syst_\pm$ of the 2 constant trajectories.

A state takes the form
\beq
\ket\psi = a_+ \ket{+} + a_- \ket{-}.
\eeq
In terms of functional integral, if the system is isolated (not coupled to the detector), it is the 0-dimensional functional integral on an homology class
\bea
\mathcal M^\syst &=& a_+ \mathcal M^\syst_+ + a_- \mathcal M^\syst_- \cr 
\psi &=& \int_{\mathcal M^\syst} e^{\frac{\ii}{\hbar}S(s(t))} = a_+ e^{\frac{\ii}{\hbar} t \mathcal L(+1)} + a_- e^{\frac{\ii}{\hbar} t \mathcal L(-1)}.
\eea

For further use, let us also introduce the value $s=0$, which is not a state of the system, but that shall be used to encode the detector without coupling to the system.

\subsection{Model of detector}

\begin{figure}
\centering
\begin{tikzpicture}[scale=1.8]
    \def\t2{-2};
    \draw[->] (-2.3,0) -- (2.3,0) node[right] {$x$};
    \draw[->] (0,-0.8) -- (0,1.2) node[above] {$V(x)$};

    \draw[blue, thick, smooth, samples=200, domain=-2.25:2.25]
        plot (\x,{0.25*(\x)^4 +.5*\t2*(\x)^2});

    \fill ({-sqrt(-\t2)},-0.25*\t2*\t2) circle (0.03);
    \fill ({sqrt(-\t2)},-0.25*\t2*\t2) circle (0.03);


    \node[above] at (-1.414,-1) {$x_-$};
    \node[above] at (1.414,-1) {$x_+$};

\end{tikzpicture}
\label{fig:Potquartic1}
\caption{The quartic 2 wells potential $V(x)=\frac{t_4}{4} x^4-\frac{t_2}{2}x^2$.}
\end{figure}
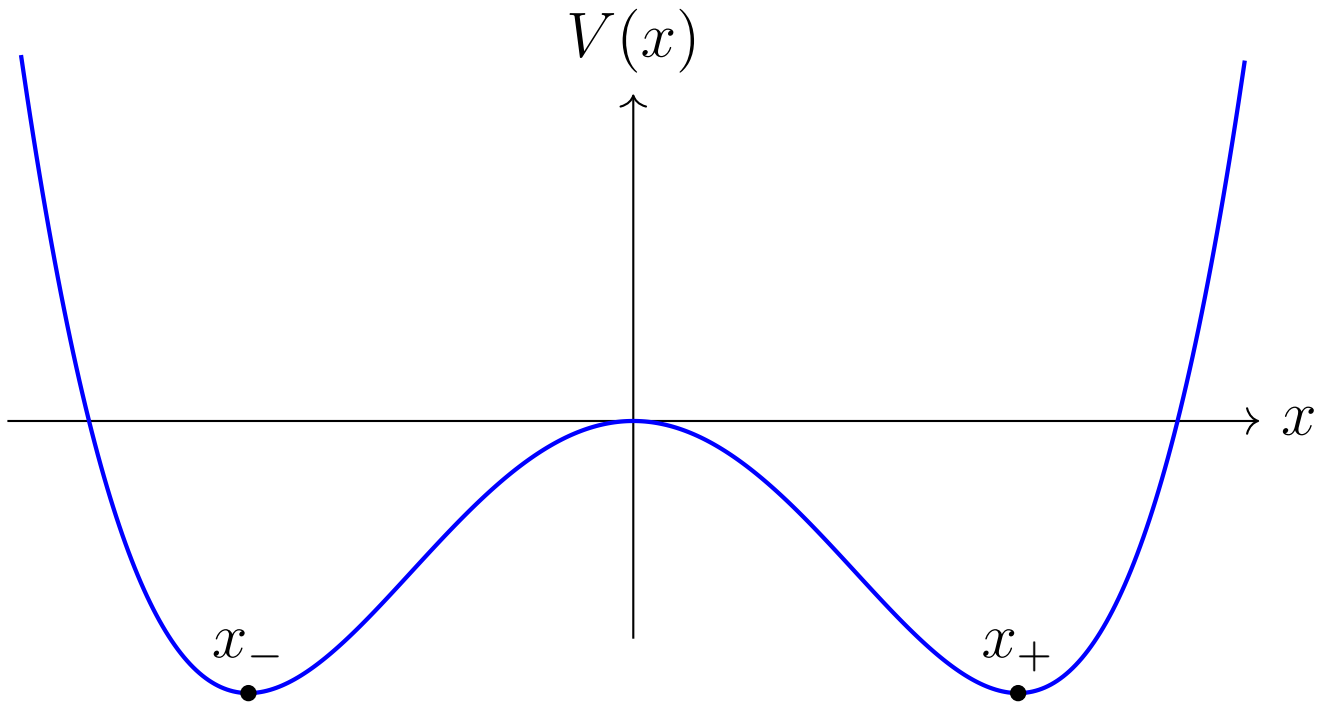

$\bullet$ Our model of detector consists of $N$ degrees of freedom, that we call $N$ "particles", that we assume identical bosonic (i.e. states will have to be symmetric). 
The classical configuration space is parametrized by positions $\x=(x_1,\dots,x_N)$, which are in principle real, but that we have to complexify to later decompose on thimble  homology classes. The action is an analytic functional of trajectories $S[\x(t)]$.
The $N$ identical particles can have mutual interactions (we shall assume that their total interaction energy is extensive of order $N$), and are placed in a confining potential $V(x)$.

At $t<0$, the potential has only one well at $x=0$ (for example $V(x)=\frac{t_4}{4}x^4$), and at $t>0$ it is modified by the apparatus, to a 2 wells potential, typically a quartic potential as in fig.~\ref{fig:Potquartic1}, which has 3 critical points $x=0$ (unstable or metastable), and $x=x_\pm$ (with $x_-=-x_+$) stable, and such that $x_\pm$ is of order 1 (let us say in centimeters), i.e. is a macroscopic distance.
\beq
V'(x_\pm)=0=V'(0)
\qquad \text{ and } \qquad 
V(x_+)=V(x_-)<V(0).
\eeq
(we could consider a potential $V(x)$ with more critical points, but we shall care only about those with minimal energy, and we assume that there are exactly 2 for a binary detector).

In our functional integral, we shall sum over all trajectories $\x(t)$, such that at $t=0$ the $N$ particles are at $x_i=0$ (i.e. very close to $0$) and with (almost) zero velocity $\dot x_i=0$.
Looking backwards at $t< 0$ (preparation of the detector) we should sum only over trajectories where the $x_i(t)$ fell into the well at $x=0$ and are in the neighborhood of $x=0$ at $t=0$ with nearly vanishing velocity.

$\bullet$ At $t\geq 0$ the particles interact with the system, with an interaction energy $-Jx_i s$, so that the energy diminishes if $x_i$ moves in the direction of the sign of $s$. The interaction vanishes if $s=0$ i.e. if not coupled to the system.
Let us call "pointer" $M$ the average position of the particles:
\beq
\text{Pointer}: \qquad \ \ M = \frac{1}{N} \sum_{i=1}^N x_i.
\eeq
We already see that $M$ will tend to evolve to acquire the same sign as $s$.
If $n_+$ (resp. $n_-=N-n_+$) particles had reached position $x_+$ (resp. $x_-$), and we define the ratio
\beq
\epsilon = \frac{n_+}{N}-\frac12,
\eeq
the pointer would be
\beq
M = \epsilon (x_+ -x_-) = 2\epsilon x_+.
\eeq
If $\epsilon$ is close to 0, the pointer is close to 0, but if $\epsilon$ is of order $O(1)$, the pointer is of order $O(1)$ i.e. macroscopic.

$\bullet$ The $N$ particles are also coupled to a bath of harmonic oscillators, and we choose the action so that the interaction with the bath occurs at a much slower pace than the interaction with the system $s$.

$\bullet$ The action of a trajectory is thus
\bea\label{eq:ActionDetectorN}
S[\x,s] &=& -N \int_{t_0}^{t_1} dt \Big( \frac{1}{N}\sum_{i=1}^N V(x_i(t)) 
- J s(t) \frac{1}{N}\sum_{i=1}^N x_i(t) + \mathcal E_{\text{int}}[ \x (t)] \Big) \cr 
&& + \sum_{i=1}^N S^\bath[x_i(t),\text{bath}(t)] .
\eea 

$\bullet$ Homology basis:
for $N$ particles, a possible homology basis can be chosen to be the symmetrized tensor product of 1-particle homology basis as in \eqref{def:symbasis0}.
Again we emphasize that this is nearly independent of the dynamics encoded in the action, this encodes the boundary requirements (initial and/or final configuration imposed). 

\subsubsection{Critical trajectories, case $N=1$, $s=0$}

\begin{figure}
    \centering
    \includegraphics[width=12cm]{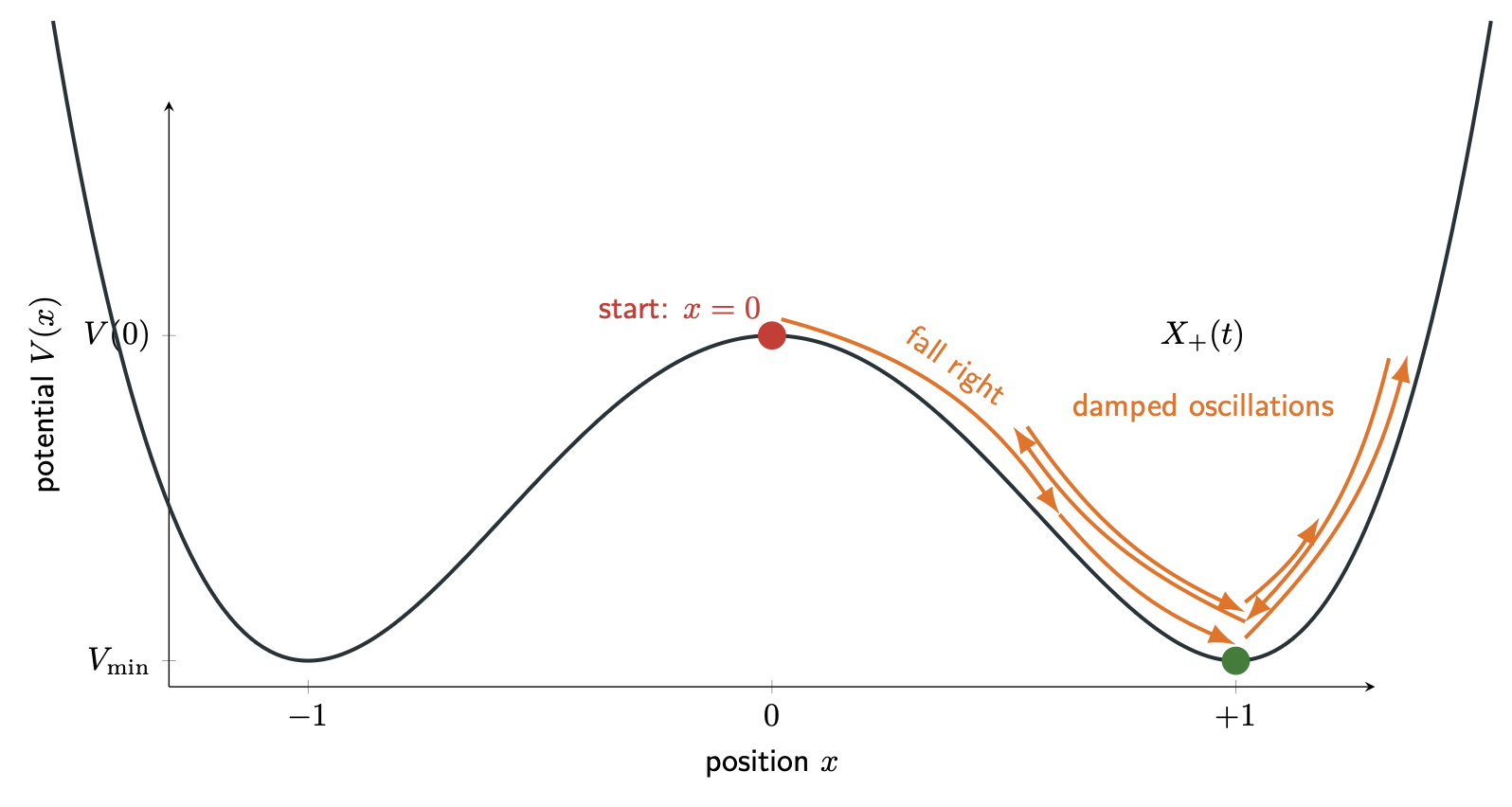}
    \caption{A 1-particle classical trajectory, with $s=0$.
}
    \label{fig:classical_traj1P0}
\end{figure}

$\bullet$ When not coupled to the system ($s=0$),  
among all the classical  trajectories for $N=1$ particle, let us distinguish the following classical trajectories (solution of the classical Newton's equation of motion):

$x_+(t)$ (resp. $x_-(t)$), for which $x(t)$ starts with $x(0)\sim 0$ and $\dot x(0)\sim 0$, then has a motion towards the right (resp. left), falling into the well $x_+$ (resp. $x_-=-x_+$), then oscillates around the well, with its energy slowly dissipated into the bath.
This involves only classical physics. See fig~\ref{fig:classical_traj1P0}.

The bath itself should also be treated as a classical system, not as in statistical physics, we consider a unique (but typical) instance of bath classical evolution.


$\bullet$ We shall simplify our model as if our 1-particle configuration space contained only these 2 trajectories $x_\pm(t)$, and thus the corresponding homology space is 2-dimensional and is generated by the thimble $\gamma_+$ (resp. $\gamma_-$) passing through $x_+(t)$ (resp. $x_-(t)$).
The 1-particle homology space is thus generated by $\gamma_+,\gamma_-$.

$\bullet$ The initial state is thus encoded as a linear combination
\bea
\mathcal M^{(\text{1-particle})} = c_+\gamma_+ + c_- \gamma_-.
\eea 

$\bullet$ Since at $t\leq 0$, and in particular at $t=0$, the trajectories $x_+(t)$ and $x_-(t)$ are not macroscopically distinguishable, the experimentalist is not able to tune the coefficients $c_+,c_-$.
These depend on the initial state of the bath and on all parameters, like a residual ambient magnetic or electric field, in a way which is not under control at $t\leq 0$.
It is only at $t>0$ that the trajectories will become distinguishable, but too late for the experimentalist to modify them. 
All what we can say so far, is that there is no reason that one of $c_+$ or $c_-$ would vanish, generically they are $O(1)$.

$\bullet$ Also, notice that the classical  trajectories don't depend on $c_+,c_-$, they rely only on classical mechanics.

\subsubsection{Many-particles $N\geq 1$}

$\bullet$ For $N\geq 1$, a basis of the homology space can be chosen as the symmetrized tensor product of the $N=1$ case, as in \eqref{def:symbasis0}.
In the 2-state case $d=2$, this can be written as the Dicke basis:
\beq \label{def:Dickebasis0}
\forall \ n=0,\dots,N, \qquad 
\Gamma_{n} = {\mathcal C_{N,n}}^{-\frac12} \sum_{s_i=\pm 1, \ \sum_i s_i = 2n-N } \otimes_{i=1}^N \gamma_{s_i}
\eeq
where 
\bea
\mathcal C_{N,n} = \binom{N}{n}=\frac{N!}{n!(N-n)!}
\eea
is the binomial coefficient, i.e. the number of terms in the sum \eqref{def:Dickebasis0}.
A homology class for the detector is a linear combination
\bea
\mathcal M^\detect = \sum_{n=0}^N C_n \Gamma_{n}.
\eea 
For example if we choose 
\bea
\mathcal M^\detect 
&=& (c_+\gamma_+ + c_-\gamma_-)^{\otimes n} \cr 
&=& \sum_{n=0}^N c_+^n c_-^{N-n} \sqrt{\mathcal C_{N,n}} \Gamma_n , 
\eea
we see that the coefficients $C_n$ are worth
\bea
C_n &=& c_+^n c_-^{N-n} \sqrt{\mathcal C_{N,n}} \cr 
 &=& (c_+ c_-)^{\frac12 N} \ (c_+/c_-)^{n-\frac N{2}}  \sqrt{\mathcal C_{N,n}} .
\eea
They scale exponentially with $n$ and $N$. In particular the ratio
\bea
\frac{C_n}{C_{N-n}} &=& (c_+/c_-)^{2n-N} = (c_+/c_-)^{2\epsilon N} \cr 
\text{where} && \epsilon = \frac{n}{N}-\frac12,
\eea 
scales like  $e^{\propto N}$.
If $|c_+|> |c_-|$, this ratio is exponentially large for $\epsilon>0$ and exponentially small for $\epsilon<0$, and vice-versa if $|c_+|< |c_-|$.

\subsubsection{Thimbles}

The next step is to find the thimbles.

- If the $N$ particles had no mutual interactions, and if the detector were not coupled to the system ($s=0$), then, for any choice of $s_i=\pm 1$,  $\x(t)=(x_{s_1}(t),x_{s_2}(t),\dots,x_{s_N}(t))$ would be a solution of the classical equations of motions, and thus $\Gamma_n$ would be a thimble.

- If the interactions are rather small (if the interaction energy is smaller that the height of the potential barrier of $V(x)$, so that a motion to the right  can't get changed to a motion to the left), we may assume that the thimbles are just small homotopic deformations of the $\Gamma_n$s and are thus in the same homotopy/homology class.

- Similarly, the interaction with the system $s=\pm 1$ is assumed to be small enough to not change the homotopy/homology class of $\Gamma_n$ (this is the case for the quartic Coulomb gaz presented in appendix \ref{App:quarticRM}).

In other words, the thimbles (in the sense of homology classes) are the $\Gamma_n$s for $n=0,\dots,N$, tensored with the system's $\M_\pm^\syst$, we have a basis of
\bea
2(N+1) \ \text{thimbles} : \ \ \Gamma_{n,s} = \Gamma_n\otimes \M_s^\syst \quad s=\pm 1, \ n=0,\dots,N.
\eea

\subsubsection{Path integral's semi-classical expansion}

The path integral wave function takes the form
\bea
\psi 
&=& \int_{\modsp_{\text{total}}} \mathcal D_{\text{detector}}[\x] \ \mathcal D_\text{system}[s] \ 
\ e^{\frac{\ii}{\hbar}S[\x,s]} 
\eea 
with action \eqref{eq:ActionDetectorN}.

The integration domain $\modsp_{\text{total}}$ encodes the initial conditions.
We assume that it is factorized between the system and the detector.
If the system starts with $\ket\psi = a_+\ket{+}+a_-\ket{-}$, we have
\bea
\modsp_{\text{total}} 
&=& \M^\detect \otimes (a_+ \M^\syst_{+} + a_- \M^\syst_{-})  \cr 
&=& (\sum_{n=0}^N \sqrt{\mathcal C_{N,n}} C_n \Gamma_n) \otimes (a_+ \M^\syst_{+} + a_- \M^\syst_{-}) .
\eea
Performing the zero dimensional path integrals on the system gives
\bea
\psi 
&=& \sum_{s=\pm 1} a_s \int_{\modsp} \mathcal \mathcal \mathcal D_{\text{detector}}[\x] \ 
\ e^{\frac{\ii}{\hbar}S[\x,s]} \cr
&=& \sum_{s=\pm 1} \sum_{n=0}^N a_s \sqrt{\mathcal C_{N,n}} C_n \int_{\Gamma_n} \mathcal \mathcal \mathcal D_{\text{detector}}[\x] \ 
\ e^{\frac{\ii}{\hbar}S[\x,s]} .
\eea

$\bullet$ If we write $n=n_+ = N(\frac12+\epsilon)$ and thus $n_-=N-n_+=N(\frac12-\epsilon)$, with $\epsilon \in [-\frac12,\frac12]$, the binomial coefficient scales at large $N$ as:
\bea
\mathcal C_{N,n_+} &=& \frac{N!}{n_+! n_-!} \cr 
&\sim & \frac{e^{-\frac{N}2 \ln{(\frac14-\epsilon^2)}} e^{-N\epsilon \ln{\left(\frac{1+2\epsilon}{1-2\epsilon}\right)}}}{\sqrt{2\pi N(1/4-\epsilon^2)}}  \cr 
&\sim & \frac{1}{\sqrt{2\pi N(1/4-\epsilon^2)}} e^{N \text{Entropy}(\epsilon)} \cr 
\eea 
where we introduced the Shanon's entropy
\bea
\text{Entropy}(\epsilon) 
&=& \frac{-1}{N} \left( n_+\ln{n_+} + n_-\ln{n_-} \right) \cr 
&=& -\frac{1}2 \ln{(\frac14-\epsilon^2)} -\epsilon \ln{\left(\frac{1+2\epsilon}{1-2\epsilon}\right)} \cr 
&=& -2\epsilon^2 + O(\epsilon^4).
\eea 
Observe that the binomial coefficient also  scales like a power $N$.

$\bullet$ A simplifying assumption (not necessary, but convenient to understand the mechanism)  is to take  $\M^\detect$ to be the $N^{th}$ power of a 1-dimensional path
\bea
\M^\detect &=& (c_+ \gamma_+ + c_-\gamma_-)^N \cr 
&=& \sum_{n_++n_-=N}  c_+^{n_+} c_-^{n_-} \sqrt{\mathcal C_{N,n_+}} \Gamma_{n_+} \cr 
&\sim & \frac{(c_+ c_-)^{\frac12 N}}{\sqrt{2\pi N}} \sum_{n_++n_-=N} e^{N \text{Entropy}(\epsilon)}   \ (c_+/c_-)^{N\epsilon} \gamma_+^{n_+} \gamma_-^{n_-}  \cr
C_n 
&=& c_+^{n_+} c_-^{n_-} \cr 
&=& (c_+ c_-)^{\frac{N}{2}} \ (c_+/c_-)^{N\epsilon} .
\eea
Notice that the prefactor $e^{N \text{Entropy}(\epsilon)} $ is maximal at $\epsilon=0$ and behaves as $e^{-2N\epsilon^2}$ for small $\epsilon$.
The entropy term is independent of $s$, and is invariant under $\epsilon\to -\epsilon$.

$\bullet$ 
In our simplified version, the path integral wave function is thus
\bea
\psi 
&\sim & \propto (c_+ c_-)^{\frac12 N } \sum_{s=\pm 1} a_s \sum_{n_++n_-=N} e^{N \text{Entropy}(\epsilon)}   \ (c_+/c_-)^{N\epsilon} \ e^{-\frac{\ii N t}{\hbar}F(s,\epsilon )} \cr 
&& \qquad \qquad \qquad\qquad  \times (\text{perturbative series of }[[\hbar]])
\eea 
where $t$ is the evolution time, and we defined the free energy $F$ per particle, as the path integral on $\gamma_{+}^{n_+} \times \gamma_-^{n_-}$:
\bea
F(s,\epsilon)
&=& \frac{\ii \hbar}{N t} \ln\Big( \int_{\gamma_{+}^{n_+} \times \gamma_-^{n_-}}
 \ e^{\frac{\ii}{\hbar}S[\x,s]}\Big) .
\eea 
$F$ depends on  $\epsilon$ and $s$. It also depends on all parameters of the system, and of time $t$. 
We may assume that for $t$ long enough the system reaches a stationary behavior, and $F$ becomes almost independent of $t$, but in fact this is not a necessitated assumption, we can keep it being dependent on $t$.

$\bullet$ Semi-classical expansion.

Since  $\gamma_{+}^{n_+} \times \gamma_-^{n_-}$ is a thimble (modulo  homotopy), we may compute $F$ in semi-classical expansion, i.e. evaluate the action for the critical trajectories $\x(t)$, and compute a sequence of $\hbar$ corrections perturbatively:
\beq 
F(s,\epsilon)
\sim  -\frac{1}{t} S[{\x}_{\text{classical}},s] + O(\hbar).
\eeq 
To leading order, since we used only classical equations of motions,  $F(s,\epsilon)$ depends analytically on $s$ and $\epsilon$.

From our assumptions on the symmetric 2 wells potential, if the wells are deep enough, it must have the following properties:

- exact symmetry:
$$ F(s,\epsilon) = F(-s,-\epsilon)$$
This implies that for $\epsilon\neq 0$, there are 2 critical trajectories with the same $F$, therefore we have tuned our detector to be on a Stokes wall, this is the metastability assumption.

- when $s=0$ (no coupling to the system), it is minimal at $\epsilon = 0$ (the particles don't prefer a side), it behaves like $\frac12 K \epsilon^2+O(\epsilon^4)$ where $K>0$ is a "chemical hardness".

- it diminishes if $\epsilon$ has the same sign as $s$.

- it takes a higher value if $s=0$ than if $s=\pm 1$.

Since $s$ can take only 3 values $s=0,1,-1$, we can write $F$ as a degree 2 polynomial of $s$, and at small $\epsilon$ it thus takes the form
\bea
F(s,\epsilon) &=& F_0 +  B (1-s^2) - \chi s \epsilon + \frac12 K \epsilon^2   + O(\epsilon^3).
\eea
$B>0$ is the height of the potential barrier, $\chi>0$ is the spin susceptibility.

We thus have, for $s=\pm 1$:
\beq
\psi 
\sim (c_+c_-)^{\frac12 N} \sum_{s=\pm 1} a_s \sum_{n_++n_-=N} \ e^{N \text{Entropy}(\epsilon)}   \ (c_+/c_-)^{N\epsilon} \
e^{\frac{-\ii N t  }{\hbar} (F_0 - \chi s \epsilon + \frac12 K \epsilon^2   + O(\epsilon^4))}  .
\eeq

$\bullet$ In appendix \ref{App:quarticRM}, we show a random matrix Coulomb gaz model that satisfies this, and we show how to compute $\chi$ and $K$ in that case.

$\bullet$ The pointer is semi-classicaly given by 
\bea
M  =  -\frac{1}{J} \frac{\partial F}{\partial s} =  \frac{\chi\epsilon}{J} +O(\hbar)
\eea 
which takes the same sign as $\epsilon$.
Separating the final states from their values of the pointer, the path integral gives
\bea
\left. \psi \right|_{\text{pointer}=\chi\epsilon/J}
&\sim& 
(c_+c_-)^{\frac12 N} \sum_{s=\pm 1} a_s \sum_{n_+ \text{ close to }N(\frac12+\epsilon)} \cr 
&& e^{N \text{Entropy}(\epsilon)}   \ (c_+/c_-)^{N\epsilon} \
e^{\frac{-\ii N t  }{\hbar} (F_0 - \chi s \epsilon + \frac12 K \epsilon^2   + O(\epsilon^3))} 
\eea 
i.e.
\bea
\ket\psi 
&\sim& (c_+ c_-)^{\frac{N}{2}}\sum_{s=\pm 1} a_s  
\sum_{n_++n_-=N}
e^{N \text{Entropy}(\epsilon)} (c_+/c_-)^{N\epsilon} \ \cr 
&& e^{\frac{-\ii N t  }{\hbar} (F_0 - \chi s \epsilon + \frac12 K \epsilon^2)} (c_+/c_-)^{N\epsilon} \ket{\text{pointer}=\chi\epsilon/J}  .
\eea

$\bullet$ The oscillatory sum over $n_+$ running from $0$ to $N$ is dominated by the stationary phase value of $n_+$ or equivalently of $\epsilon$. Taking the derivative of the free energy with respect to $\epsilon$ gives
\beq
\frac{\partial F}{\partial \epsilon} =  K\epsilon -\chi s +  O(\hbar) = 0
\eeq 
(notice that the entropy term and the $\ln{(c_+/c_-)}$ term are in the $O(\hbar)$, they are invisible at this scale), i.e.
\beq
\epsilon = \frac{\chi}{K} s + O(\hbar) .
\eeq 
The extremal value of $\epsilon$ depends on $s$, it takes the same sign as $s$. 

The sum can be approximated by restricting to only these extremal $\epsilon$, we thus get
\bea
\label{eq:PsiSum2}
\ket\psi 
&\sim& e^{\frac{-\ii N t  }{\hbar} (F_0 - \frac{\chi^2}{2K} +  \dots)} (c_+ c_-)^{\frac{ N}{2}} \cr 
&& \left( a_+
(c_+/c_-)^{ \frac{\chi}{K} N} \ket{\text{pointer}>0} + a_-
(c_+/c_-)^{- \frac{\chi}{K} N} \ket{\text{pointer}<0} \right) \ 
  \cr
  && + \text{neglected}.
\eea 
Here we wrote only the sum of the two dominant  terms to illustrate the mechanism, neglecting all the others, but in fact, the other values can be taken into account as a wave--packet of about $\sim\sqrt{N}$ values of $n_+$ centered around the extremal value  $N(\frac12+\epsilon)$. This would have the effect of changing the pointer only microscopically (of order $(1+O(1/\sqrt{N}))$ effect), and of multiplying the 2 terms by a multiplicative  prefactor, which is symmetric under $(s,\epsilon) \to (-s,-\epsilon)$, and can thus be projectively factorized out, and not relevant for the understanding of the mechanism.

- Remark that since the extremal $\epsilon$ depends on $s$, eventhough  the homology class was factorized between system and detector, the dominant terms are not factorized, they are entangled.

\subsubsection{Detector axioms}

This model satisfies all the axioms for a detector:

- the initial state is factorized between system and detector, they are independent.

- the final state (which is in fact the same as the initial state, but decomposed on the thimble basis) is dominated by a sum of 2 terms (the others being  exponentially smaller), of the form \eqref{eq:defdetectorentangled}, entangling the detector to the system.

- in these 2 states, the pointer  $M$ takes distinct macroscopic values 
\beq 
M= \frac{\chi\epsilon}{J}=s \frac{\chi^2}{KJ}=s M_0
\eeq 
which are macroscopic (of order $M_0=O(1)$), and  take the same sign as $s$, therefore it is a good pointer.

- if $a_-=0$ (resp. $a_+=0$), there is only one term in the sum \eqref{eq:PsiSum2}, the system surely collapses, and the pointer  is deterministically $s M_0$.
It thus verifies the "sure detection of eigenstates" axiom of a detector.

- and, since it is a path integral computation, it follows all the laws of quantum physics. What we did was merely a rewritting of the path integral in the thimble basis.

- Remark also, that if the system were not coupled ($s=0$), the extremal value of $\epsilon$ would be $\epsilon=0$, the pointer would remain at $M=0$, nothing would be measured.

\smallskip
All this ensures that our model satisfies the required axioms for a detector.

\subsubsection{Consequences: non deterministic collapse}

As we have seen this model was designed to satisfy the axioms of a detector, but in addition it yields the following properties:

$\bullet$ it \textbf{implies collapse}.
Indeed, if $a_+ a_- \neq 0$, there are 2 terms in the sum, whose ratio's absolute value is
\beq
\frac{|a_+|}{|a_-|} (|c_+|/|c_-|)^{2\frac{\chi}{K} N}.
\eeq
Therefore:

- if $|c_+|>|c_-|$, the $s=+$ term is exponentially larger that the $s=-$ term: the system collapses to the $+$ state.
The pointer  takes the macroscopic value
$M = +M_0$ up to $O(e^{-\propto N})$,

- if $|c_-|>|c_+|$, the $s=-$ term is exponentially larger that the $s=+$ term: the system collapses to the $-$ state.
The pointer  takes the macroscopic value
$M = -M_0$.

It is the same effect as for the Ising magnetization in section~\ref{App:Ising}.
Collapse comes from the semi-classical approximation at large $N$. 
The good way of parametrizing semi-classical approximation is through the semi-classical homology coefficients $c_+,c_-$. 
These coefficients, are practically invisible:  they appear at order $O(\hbar)$ compared to the energies. 
Their ratios (and only ratios make sense) are exponential in $N$, which implies that generically only one dominates. Up to a projective  global factor it is like one coefficient is 1, the other is 0 (on/off effect): this is collapse.

$\bullet$ \textbf{Randomness:} $c_+,c_-$  are very complicated transcendental complex and non-continuous functions of the initial state of the detector+system and of all parameters.
They are impossible to control and to know. Their experimental detection is impossible because, since we can measure only ratios, up to any attainable  numerical or experimental precision, they are equivalent to $1$ and $0$ .
They are functions of initial conditions, and of environment, for example they could be influenced by a residual electro-magnetic field, by thermal fluctuations... and we have built our detector to be very close to a Stokes wall, so very close to the place where the coefficients have discontinuities. 
They are therefore extremely sensitive of order $O(1)$ to initial conditions and to precise values of all parameters.
Although they are deterministic, in practice they are not determinable, they can be considered random.
It is practically impossible to predict if $|c_+|>|c_-|$ or $|c_-|>|c_+|$ i.e. to which state the system collapses.
This is the same mechanism that explains the spontaneous magnetization of the Ising model, as we recalled in section~\ref{App:Ising}.
The values of the coefficients $c_+$ and $c_-$ were fixed since before the detection started, they were already the same at $t<0$. But at $t<0$, the trajectories $\x_+(t)$ and $\x_-(t)$ were macroscopically undistinguishable and impossible to adjust. 

$\bullet$ Determinism and \textbf{pre-determination:} whether we will measure $+$ or $-$ (or dead/alive), i.e. whether $|c_+|>|c_-|$ or $|c_-|>|c_+|$, was predetermined at $t<0$ since they are  coefficients of the (unique) state of the whole universe (it was determined millions of years ago, as in Bell's joke), but impossible to know until the measurement was performed, i.e. until the we had a metastable situation where the $+$ and $-$ trajectories become macroscopically distinguishable. Putting a system in such a fine--tuned metastable state is a physicist skill and requires a phd, Bell was somehow right, but contrarilly to Bell's joke, it didn't jump, it was just revealed by the measurement.

$\bullet$ \textbf{Born's rule:}
randomness comes from the quasi-random distribution of the coefficients $c_+,c_-$, i.e. of initial conditions and of all parameters, and of being on one side of the wall or the other.
When the parameters cross a Stokes wall, the homology coefficients $c_{s,i}$ jump by linear combinations with some other $c_{s',j}$ and also linear combinations with $a_+$ and $a_-$.
The random distribution of the $c_{s,i}$, may thus depend also on $a_+$ and $a_-$. It is very hard to derive this random distribution directly, it is as if it were a result of a random walk across Stokes walls. What we may expect is that at large $N$ they would obey a rather universal law of large numbers, independent of the dynamics.

In fact this is what happens, thanks to Gleason's theorem: context independance of the detector implies that the randomness of the collapse must obey Born's law (because this is the only probability law compatible with the Hilbert space structure and context independence hypothesis).

However, since we have an explicit model, we don't have to use Gleason's theorem, and in section \ref{sec:Born} below, we shall propose a derivation of Born's rule from our model.

$\bullet$ \textbf{No hidden but invisible variables:} 
The semi-classical homology coefficienst are not  "hidden variables", they don't correspond to some "definite properties" of the particles, they are purely quantum, they are the coordinates of the full quantum state in the thimble basis. 
However, these homology variables, due to their exponential behavior in $N$  are invisible as soon as there is collapse, unless one is able to measure a $e^{-2N\frac{\chi}{K}}$, which is impossible, even in numerical experiments.


$\bullet$ What happens after measurement ?
As the system (electron...) goes far away from the detector it ceases to interact with it.
The detector's state can be considered as a prefactor entering the "rest of the universe" prefactor. It will continue to evolve, but in a factorized way. Similarly the detector continues to interact with the bath to dissipate its energy. 
Thus up to a prefactor, the part that depends on our system becomes independent from the detector.
This implies that \textbf{the collapse remains forever after the measurement}.

$\bullet$ \textbf{Relaxation:} we assumed the detector coupled to a bath, so that it will dissipate its energy in the bath and relax to its minimum. However, this is not necessary to assume that: even without a bath, the macroscopic semi-classical states encoded by $\Gamma_n$ are distinguishable, and there is a macroscopic pointer $M\neq 0$, even without relaxation: the particles that went to the right oscillate indefinitely on the $x>0$ side, and the particles that went to the right oscillate indefinitely on the $x<0$ side, and the proportion of particles to the right is higher if $s>0$ (lower if $s<0$) so that there is a macroscopic $M(t)$ that oscillates around a positive (resp. negative) macroscopic value.
Of course any system will eventually relax, but relaxation is not the origin of collapse.

$\bullet$ \textbf{Decoherence:} if the initial state of the system was $\ket{D_0} \otimes (a_+\ket{+}+a_-\ket{-})  $, the final state is either (up to exponential small terms)  $\ket{D_+}\otimes\ket{+} $ or $\ket{D_-}\otimes\ket{-} $.
After the particle leaves the detector, it no more interacts with it, the prefactor $\ket{D_\pm}$ can be included in the "rest of the universe" global factor. The state is then $\ket{\pm}$ times this prefactor.

The states $\ket{D_+}$ (resp. $\ket{D_-}$) that appear as prefactors, have their own phase coming from interactions of $N$ atoms: the homology coefffients typically have a phase $\phi = \sum_{i=1}^N\operatorname{Arg} c_{s_i,i}$, in other words a random phase. This implies that after interaction with the detector, the phase has been randomized. This is a well known effect. This decoherence is unavoidable as soon as we take the tensor product with a state of random phase.
Decoherence is not related to collapse, it is related to taking tensor product with a state of random phase.

$\bullet$ Can the collapse be "undone" ?
Is it possible to reverse the dynamics to undo the collapse ? Remark that changing the time direction amounts to changing the sign of the action $S\to -S$, and then remark that the thimbles of $S$ are not thimbles of $-S$ (steepest descent paths become steepest ascent by reversing the sign). Undoing the collapse would require another dynamics, and would have to be done before any decoherence and thermal relaxation. In practice this is just undoable.

$\bullet$ About unitarity: Since our model was computing path integrals, all laws of quantum physics, in particular unitarity, is built in. 
We could wrongly have the impression that we start from a state $a_+\ket{+}+a_-\ket{-}$ and end with a state $a_+ (c_+/c_-)^{+N\epsilon} \ket{+}+a_- (c_+/c_-)^{-N\epsilon}\ket{-}$, and thus the sum of square norms seems not conserved. 
But in fact the initial state already contained the same coefficients in the tensor product with the detector. In our setting, in the homology space, the evolution matrix is the identity matrix, which is clearly unitary. Since what we have done is just a change of basis, no information has been lost. 
Moreover, unitarity should be considered carefully, because states are to be considered projectively, only up to a global factor. 
What has changed after measurement is not the state, but the fact that we decided to consider only the projection of the entangled detector+system state onto a system state and treat the detector's part as "rest of the universe" global prefactor.

\subsubsection{Born's rule}
\label{sec:Born}

Although in principle Born's rule is by Gleason's theorem the only one compatible with the principles of quantum physics, let us see that it can also be derived from our model.

Thimbles play the role of "integer homology classes" (like in 1 dimension: homotopy classes of Jordan arcs are integer homology classes).
This implies that there is a canonical norm, assigning norm $1$ to simple integer homology classes.
The homology class $\modsp$ of the detector belongs to the symmetric space $\mathcal H_{N} = \operatorname{Sym}^N(\CC\times \CC)$, and can be decomposed on the Dicke basis \eqref{def:Dickebasis0}. 
The system's motion takes place in a 2 dimensional space 
$$ \mathcal H_{\text{system}} = \operatorname{Span}(\M^\syst_+,\M^\syst_-) . $$

Any normalized homology class  in $ \mathcal H_N \otimes \mathcal H_{\text{system}}$ can be  decomposed as:
\beq
\mathcal M_{\text{total}}
= \sum_{n=0}^N C_{n,+} \frac{1}{\sqrt{\mathcal C_{N,n}}}  \Gamma_n \otimes \M^\syst_+ + \sum_{n=0}^N C_{n,-} \frac{1}{\sqrt{\mathcal C_{N,n}}} 
\Gamma_n \otimes \M^\syst_-
\eeq
where normalized means that, with the norm inherited from integer cycles, we have
\beq
\sum_{n=0}^N \frac{|C_{n,+}|^2}{\mathcal C_{N,n}} + \sum_{n=0}^N \frac{|C_{n,-}|^2}{\mathcal C_{N,n}} =1 .
\eeq 
We choose our initial state so that the system's part is fixed i.e.
\bea
\sum_{n=0}^N \frac{|C_{n,+}|^2}{\mathcal C_{N,n}}  = |a_+|^2  \cr 
\sum_{n=0}^N \frac{|C_{n,-}|^2}{\mathcal C_{N,n}} = |a_-|^2 \cr 
|a_+|^2+|a_-|^2=1 .
\eea
Then, since the homology coefficients are "unknowable", let us consider that they are random, more precisely we assume that the $\td C_{n,\pm} = C_{n,\pm}/\sqrt{\mathcal C_{N,n}}$ are randomly isotropically distributed on the complex hyper-spheres of radius $|a_\pm|$ of dimension $N+1$, i.e. their norm squares follow a Dirichlet law, while the phases are uniform random i.i.d.:
\bea
(|\td C_{0,+}|^2,|\td C_{1,+}|^2,\dots,|\td C_{N,+}|^2) \sim |a_+|^2 \text{Dirichlet}(1,1,\dots,1)
\ , \
\operatorname{Arg} \td C_{i,+} \sim \text{Uniform}([0,2\pi]) \cr 
(|\td C_{0,-}|^2,|\td C_{1,-}|^2,\dots,|\td C_{N,-}|^2) \sim |a_-|^2 \text{Dirichlet}(1,1,\dots,1)
\ , \ 
\operatorname{Arg} \td C_{i,-} \sim \text{Uniform}([0,2\pi]) \cr 
\eea
The marginal of any $|\td C_{n,\pm}|^2$ is then a Beta law (independent of $n$)
\beq
|\td C_{n,\pm}|^2 \sim |a_\pm|^2 \text{Beta}(1,N).
\eeq
In other words the probability density of $x=|\td C_{n,\pm}|^2/|a_\pm|^2$ is
\bea
\text{p.d.f.}(x) &=& N(1-x)^{N-1} dx \cr 
\text{c.d.f.}(x) &=& 1-(1-x)^{N} .
\eea
In the large $N$ limit, the Beta law becomes the exponential law: for $x=|C_{n,s}|^2$ and for $s=\pm 1$ we have
\bea
\text{p.d.f.}(x) &=& \frac{N}{\mathcal C_{N,n}|a_s|^2} \ e^{-\frac{N}{\mathcal C_{N,n}|a_s|^2} x}dx \cr 
\text{c.d.f.}(x) &=& 1-e^{-\frac{N}{\mathcal C_{N,n}|a_s|^2} x} .
\eea

We have seen that the largest contribution to the wave function is dominated by the coefficients $C_{n,+}$ and $C_{N-n,-}$ with $n=N(\frac12+\epsilon)$, $N-n=N(\frac12-\epsilon)$ and  $\epsilon = s \chi/K$.
Therefore the probability to measure  $+$, is related to the probability that $|C_{n,+}|>|C_{N-n,-}|  $ :
\bea
\Proba(\text{observing }+)
&=& \Proba\left(|C_{n,+}|^2 > |C_{N-n,-}|^2 \right) \cr 
&=&  \frac{N}{\mathcal C_{N,n}|a_+|^2 } \frac{N}{\mathcal C_{N,N-n}|a_-|^2}  \int_{0}^\infty dx e^{-\frac{N}{\mathcal C_{N,n}|a_+|^2} x} \int_{0}^x dy    e^{-\frac{N}{\mathcal C_{N,N-n}|a_-|^2} y} \cr 
&=& \frac{N}{\mathcal C_{N,n}|a_+|^2} \int_{0}^\infty dx  e^{-\frac{N}{\mathcal C_{N,n}|a_+|^2} x} \left(1- e^{-\frac{N}{\mathcal C_{N,N-n}|a_-|^2}x}\right) \cr 
&=& \frac{N}{\mathcal C_{N,n}|a_+|^2} \int_{0}^\infty dx \left(  
e^{-\frac{N}{\mathcal C_{N,n}}\frac{1}{|a_+|^2} x}
-
e^{-\frac{N}{\mathcal C_{N,n}}\left(\frac{1}{|a_+|^2}+\frac{1}{|a_-|^2}\right) x} \right) \cr 
&=& 1- \frac{1}{|a_+|^2} \frac{1}{\frac{1}{|a_+|^2}+\frac{1}{|a_-|^2}} \cr 
&=& \frac{|a_+|^2}{|a_+|^2+|a_-|^2}  .
\eea
This is Born's rule, which we derived from the assumption of random isotropic homology coefficients on the $N$ dimensional sphere in $\mathcal H_N$.

Notice that this probability is independent of $N$ and of $n=N(1/2+\epsilon)$, and more generally independent of the dynamics and of any parameters: it is universal.

The fact that the probabilities are the norm squares, appears a consequence of the uniform Haar distribution in the symmetric space.
The fact that probabilities of independent subsystem are mutiplicative, implies additive property of square-norms of independent systems. This implies that properties that can be measured independently, must be orthogonal (their square-norms add), therefore this implies the Hilbert-space structure of the space of "measurable" states.

A question that we may ask, is: {\it is the "Hilbert space principle" necessary in quantum physics}, or does it follow from Born's rule, rather than preceding it ? In other words, we could consider using Gleason's theorem backwards.

Remark: role of complex numbers.
Had we assumed the coefficients $C_{n,s}$ real rather than complex, the real Dirichlet distribution of $N$ real variables whose sum of squares is $1$, would be $\text{Dirichlet}(\frac12,\frac12,\dots,\frac12)$, and would give the marginal $B(\frac12,\frac12 N)$, whose large $N$ limit would be the law with p.d.f. $\frac{1}{\sqrt\pi}e^{-x}dx/\sqrt{x} = d\operatorname{Erf}(\sqrt{x})$. Born's law would be replaced by $\Proba\left(|C_{n,+}|^2 > |C_{N-n,-}|^2 \right) = \frac{2}{\pi} \operatorname{Arctan}(|a_+|/|a_-|)$. It would look quite different and would not give an exponential law for the norm-squares. The multiplication of independent probabilities would not amount to addition of square-norms, and would be unrelated to the Hilbert-space structure.
We see that the role of complex numbers is again crucial.

\subsection{The flaw in the paradox}
\label{sec:flaw}

Our model follows the laws of quantum physics, and implies collapse. This seems to contradict the reasoning that led to the Schroedinger's cat paradox...
However, here we can see where the reasoning was wrong.
The error was to assume that it is possible to make repeated experiments with the same initial conditions. In our model it is not possible due to extreme sensitivity to initial conditions of the environment. 
The Schr\"odinger's cat paradox reasoning was assuming the "reproducibility" hypothesis, but this hypothesis is unachievable in practice. For small $N$ the homology coefficients $c_\pm$ depend analytically on the parameters, so  an approximate reproducibility is possible, but for large $N$, any tiny difference of initial condition will be exponentially magnified.

In classical physics, the (approximate) reproducibility hypothesis is usually made, but in macroscopic quantum physics, the least that we can say is that  

{\it experimental evidence shows that reproducibility is not satisfied.}

In other words: to produce a macroscopic pointer from a microscopic measure we need a large exponential amplification. This amplification also amplifies the experimental uncertainties and fluctuations, and somehow it was naive to think that we could have reproducibility in a mechanism that relies on exponential amplification.

\medskip

In the end, there is no paradox. 
The laws of quantum physics hold true to all scales, they obey linearity, unitarity, and they are deterministic.

The randomness is in the macroscopic large $N$ measurement process (or in fact in any interaction with a large $N$ macroscopic system, not necessarily a measurement), it comes from our impossibility to reproduce exactly the same initial conditions, it is the fact that any tiny modification of initial conditions and environment parameters, gets exponentially magnified by $e^{\propto N}$.
The randomness comes from wall-crossing, which is a process  independent from the dynamics, it takes place in the homology space, it is of geometrical and topological nature, it decouples from the dynamics, it is universal, and this is why the randomness universally obeys Born's rule.

\section{How to observe a superposed state ? Thermal fluctuations}

This section here is more speculative, and needs to be adapted for more detailed settings.
Macroscopic superpositions can occur only close to Stokes walls (this is a necessary but not sufficient condition, we must also tune the coefficients $c_\pm$).

The distance from a critical point to a Stokes wall, is given by evaluating the difference of action at two critical points, in units of $\hbar$.

Uncertainties on the parameters of the action may come from environmental variables, like a residual electric or magnetic field, it is the experimenter's skill to shield them as much as possible.

And there are also at least the thermal fluctuations.
The action typically behaves as $ t \times \text{Energy}$, and the fluctuation dissipation theorem says that the thermal fluctuations of energy are proportional to the temperature $T$ and to $\sqrt{N}$
\beq
\Delta E \sim k_B T \sqrt{ N} \ \sqrt{ \bar C_V/R}
\eeq
where $\bar C_V$ is the heat capacity per mol, and $R$ is the perfect gaz constant ($=8.31 J/(mol . K)$) and $k_B=R/\mathcal N$ is the Boltzman constant.
We thus require that thermal fluctuations would change the distance to Stokes walls by at most of a few units of $\hbar$, i.e. in order of magnitude at most not greater than
\beq
 t  \Delta E  \lesssim \hbar
\eeq
i.e.
\beq
\label{BoundtauTN}
 t  T \sqrt{N} \lesssim \frac{\hbar}{k_B \sqrt{\bar C_V/R}}= \frac{\hbar \mathcal N}{R \sqrt{\bar C_V/R}} = \frac{10^{-11}}{ \sqrt{\bar C_V/R}}.
\eeq

- For a perfect gaz we have $\bar C_V/R=\frac32$, and for most materials $\bar C_V/R$ is a 1 or 2 digits number, so that the necessary condition would be 
$$ t  T \sqrt{N} \lesssim 10^{-11} .$$
It is impossible for any $N$ to reach such low $ t  T$.

- for an insulator (very low heat capacity) with gap $\Delta$ (measured in temperature) we typically have $\bar C_V/R=(\Delta/T)^2 e^{-\Delta/T}$.
The requirement that termal fluctuations would not exceed the bound, gives at least
$$
\frac{\Delta}{T} \gtrsim (46+2\ln{ t } + 2\ln{\Delta} + \ln{N} )
$$
In practice $T\leq \frac{ \Delta}{50}$ may be sufficient.
$\Delta$ is typically of order $100K$, so that this  corresponds to $T\lesssim$ a few degrees Kelvin, and the limit decreases as $\log N$ increases.

The condition \eqref{BoundtauTN} is a very conservative necessary condition for not destroying a superposition, it is a minimal requirement, it is not at all a sufficient condition.
Many other uncertainties on the initial conditions could destroy the fine-tuning. Thermal fluctuations are only one possibility among many.

A cat with $N>10^{26}$ atoms, at room temperature, and for $ t >1ms$ is well beyond the bound, it is impossible to observe a cat in superposition.

At the date of writting this article, the largest superposition observed in laboratory, was achieved early 2026 by \cite{Nano2026}, with $N\sim 7000$ degrees of freedom, $T=77K$ and $ t \sim 5\mu s$, which satifsies our bound for an insulator of gap about $\Delta\sim 300K$.

\section{Wave/material--point--particle duality}

I would like to add the following short section, independent from the rest. It doesn't propose any new model nor new phenomenon,  it aims at clarifying some already well known fact, but which is often presented in popular literature as a "paradox". It is not a paradox at all, and the explanation has been long known.

This is the famous counter-intuitive "Wave/material--point--particle duality". 

Consider a particle described by a wave function
\beq 
\ket\psi = \sum_x \psi(x)\ket{x}.
\eeq
It is typically a wave, delocalized, $\psi(x)$ can be non-zero for all $x$, the wave is spread everywhere.

Now put an array of detectors at positions $x_1,\dots,x_k$.
What is observed, is that either the particle is missed by all detectors, or exactly one detector detects the particle, never several detectors. 
It seems that, when we try to detect it, the particle ceases to be a delocalized wave, it seems to behave as a material--point--particle, present at only one location, never at several locations simultaneously (unlike a wave).
This is often presented as the paradox that particles behave as waves as long as we don't try to observe them, and behave as material--point--particles when observed.

In fact this is not a paradox and the explanation is quite simple and well known:
Each detector $D_i$ can take 2 values $\ket{1}$ if the particle was detected at position $x_i$ and $\ket{0}$ if it was not detected.
Since each detector is local, the evolution operator of the $i^{th}$ detector is of the form:
\beq
\ket{x}\otimes \ket{0} \mapsto
\begin{cases}
\ket{x_i}\otimes \ket{1} \qquad \text{ if } x=x_i \cr 
\ket{x}\otimes \ket{0} \qquad \text{ if } x\neq x_i \cr 
\end{cases}
\eeq
and thus by linearity, for $\ket\psi = \sum_x \psi(x)\ket{x}$
\beq 
\ket{\psi}\otimes \ket{0} \mapsto \psi(x_i)\ket{x_i}\otimes \ket{1} +  \sum_{x\neq x_i} \psi(x) \ket{x}\otimes \ket{0} .
\eeq 
For $k$ detectors, because locality, only the detector at $x_i$  evolves to the detected state:
\beq
\ket{x_i}\otimes \ket{0,0,0,\dots,0}
\mapsto
\ket{0,\dots, 0, \overset{\overset{i}{\downarrow}}{1},0,\dots,0}.
\eeq
For the initial state
\beq 
\ket\psi = \ket\psi \otimes \ket{0,0,0,\dots,0}.
\eeq 
by linearity, the evolution gives
\bea
\label{eq:Psidetectionarray}
\ket\psi 
&\to & \sum_{i=1}^k \psi(x_i) \ket{x_i} \otimes \ket{0,\dots, 0, \overset{\overset{i}{\downarrow}}{1},0,\dots,0} \cr 
&& + \sum_{x \notin \{x_1,\dots,x_k\}} \psi(x) \ket{x} \otimes \ket{0,\dots,0} .
\eea

The important fact is that there is never any state of the form 
$$ \ket{0,\dots, 0, \overset{\overset{i}{\downarrow}}{1},0,\dots, 0, \overset{\overset{j}{\downarrow}}{1},0,\dots,0} $$
created by this evolution.
There is never a state in which 2 detectors have detected.
This is a mere consequence of linearity and locality, nothing else.

There is not physically a material--point--particle, physically there is only a wave function.
Although the wave function is delocalized, the detection is always local. This is merely because of the measurement process which has to obey the locality principle.

Then, in addition to that, detection creates collapse: after beaing measured at a position $x_i$, the wave function will contain only one of the terms of \eqref{eq:Psidetectionarray}, i.e typically one $i$ selected randomly (with Born's rule probability $\propto |\psi(x_i)|^2$): 
$$
\ket{x_i}\otimes \ket{0,\dots, 0, \overset{\overset{i}{\downarrow}}{1},0,\dots,0}
$$
(all the other terms being exponentially damped), and it will remain so forever.
So, in the end, it is indeed quite true that particles are waves, but collapse to nearly "material--point--particles" when they interact with a large $N$ detector.

\section{Conclusion}

We have proposed a model of measurement that satisfies the requirements of a measurement device, and as a byproduct, it explains why "small $\hbar$+large $N$" imply collapse and Born's rule. 
The ingredients of the model are the following:

- a key ingredient is meta-stability: there exist 2 macroscopically different classical motions with the same action.
This is what can turn a microscopic quantity into a macroscopic pointer. 

- it turns out that meta-stability is also the condition of having fine-tuned the system close to a wall of marginal stability (defined as having 2 classical motions with the same real part of the action).

- the mechanism relies on the following decomposition of the factorized state (detector$\otimes$system) as the exact semi-classical sum
\bea
&& \ket{\text{Detector+system}} \cr 
&=& \left( \sum_{n=0}^N \sqrt{C_{N,n}} c_+^n c_-^{N-n} \ket{n} \right) \otimes \left( a_+ \ket{+} + a_- \ket{-} \right)  \qquad \qquad (=\text{factorized})\cr 
&=& a_+  \sum_{n=0}^N \sqrt{C_{N,n}} c_+^n c_-^{N-n} e^{\frac{\ii}{\hbar} S(X_n,+)} \ket{n,+}   \cr 
&& + a_-  \sum_{n=0}^N \sqrt{C_{N,n}} c_+^n c_-^{N-n} e^{\frac{\ii}{\hbar} S(X_n,-)} \ket{n,-}   \cr 
&=& a_+  \sum_{n=0}^N \sqrt{C_{N,n}} c_+^n c_-^{N-n} e^{\frac{\ii t N}{\hbar} F(\frac{n}{N}-\frac12,+)} \ket{\text{pointer}=\chi(n/N-\frac12)/J,+}   \cr 
&& + a_-  \sum_{n=0}^N \sqrt{C_{N,n}} c_+^n c_-^{N-n} e^{\frac{\ii t N}{\hbar} F(\frac{n}{N}-\frac12,-)} \ket{\text{pointer}=\chi(n/N-\frac12)/J,-}   .
\eea
The oscillatory sum over $n$  in the first line is dominated by the term such that $dF(\epsilon,+)/d\epsilon=0$, i.e.   $n=n_0 = N(\frac12 + \epsilon_0)$ with $\epsilon_0=\frac{\chi}{K}$, while in the second line it is dominated by the term $n=N-n_0=N(\frac12-\epsilon_0)$, leading to
\bea 
\ket{\text{Detector+system}}
&\sim& a_+  \sqrt{C_{N,n_0}} c_+^{n_0} c_-^{N-n_0} e^{\frac{\ii t N}{\hbar} F(\epsilon_0,+)} \ket{\text{pointer}=\chi \epsilon_0/J,+}   \cr 
&& + a_-  \sqrt{C_{N,N-n_0}} c_+^{N-n_0} c_-^{n_0} e^{\frac{\ii t N}{\hbar} F(-\epsilon_0,-)} \ket{\text{pointer}=-\chi \epsilon_0/J,-}   \cr
&\sim& \sqrt{C_{N,n_0}} (c_+ c_-)^{N/2} e^{\frac{\ii t N}{\hbar} F(\epsilon_0,+)} \cr 
&& \Big( a_+  (c_+/c_-)^{N\epsilon_0} \ket{\text{pointer}=+M_0,+}   \cr 
&& + a_-  (c_+/c_-)^{-N\epsilon_0} \ket{\text{pointer}=-M_0,-}   \Big) .
\eea
The term $e^{\frac{\ii t N}{\hbar} F(\epsilon_0,+)}=e^{\frac{\ii t N}{\hbar} F(-\epsilon_0,-)}$ factorizes thanks to metastability.
The dominant terms thus give an entangled superposition, which satisfies the axioms for a detector.

%
%
%
%
%
- Due to large $N$, the homological coefficients tend to be "on/off": if $|c_+|>|c_-|$, the $+$ state has a coefficient exponentially larger, while if $|c_+|<|c_-|$, it is the $-$ state that is exponentially larger.
As soon as $|c_+|\neq |c_-|$, the system collapses on one of the two states. 
Let us mention that this was not a requirement for a detector, but this is a consequence of large $N$ in the semi-classical small $\hbar$ asymptotics limit, and we recall that the large $N$ requirement comes from the fact that we want a result readable at human scale, it is not a requirement from the laws of quantum physics. 
Therefore, \textbf{indeed collapse is due to being measured by a macroscopic observer}.
In this sense, Copenhagen's interpretation is right.

- The collapse is due to subleading contributions of order $\hbar/ t $ smaller than the energy, if $|c_+|>|c_-|$ we have
\bea
\frac{\hbar}{\ii t N}\ln \Psi
&\sim& \overbrace{F(\epsilon_0,+)}^{\text{energy}} -  \overbrace{\ii \frac{\hbar}{2t}\left(\frac{1}{N}\ln{C_{N,n_0}} + \ln{(c_+ c_-)}\right)}^{\text{irrelevant common prefactor}} \cr
&&  - \overbrace{\ii \frac{\hbar}{t}\ln{(c_+/c_-)}}^{\text{leading homology coefficient}}
- \overbrace{\ii \frac{\hbar}{Nt} (c_-/c_+)^{N\epsilon_0}}^{\text{collapsed coefficient}} + \dots
\eea
the dominant homology term $\ln{(c_+/c_-)}$ appears at order $\hbar/t$ (very small) compared to the energy, and the sub-dominant homology term $(c_-/c_+)$ appears with a prefactor $\hbar/Nt$ (much smaller) and moreover is at power $N$, it is extremely subleading (exponentially smaller)  and is invisible to any degree of numerical precision.

- What controls the collapse are the semi-classical homology coefficients $c_\pm$. 
Mathematically they correspond to decomposing the initial path integral domain into thimbles. 
In practice they can't be computed, they are discontinuous transcendental complex functions of the initial conditions of the $N$ degrees of freedom, and of all the environment parameters (ambient electric/magnetic field, temperature...). 
They are discontinuous, so that they can have jumps of order $O(1)$ even for extremely small variations of the parameters.
There is no hope to measure $C_+$ and $C_-$ or their ratio, from experimental data. They are invisible.
They are uncontrollable and unreproducible, which makes them random in practice. 

- In order to have a metastable system, we chose the parameters very close to a wall, the randomness is due to being on one side of the wall or the other.
This randomness is decoupled from the dynamics and the details of the system, this is a random wall-crossing process, independent of the dynamics, it is thus a universal process. 

- According to Gleason's theorem, the randomness should obey Born's rule. 

- However, without assuming Born's rule, assuming that the homology coefficients are randomly isotropically distributed in the homology space of the system, we can derive Born's rule.
Using Gleason's theorem backwards, then implies the construction of a Hilbert scalar product for all "measurable" observables.
In fact we may ask if we could discard the Hilbert-space principle, and in particular could we consider more general spaces, beyond Hilbert, maybe without a well defined scalar product, were not everything can be measured by a macroscopic local detector... This raises many questions.

- The flaw in the reasoning leading to the Schr\"odinger's cat paradox was to assume reproducibility. But, as all quantum physicists know and experience in their daily practice: macroscopic quantum measurements are not reproducible.
This model explains where the non-reproducibility comes from: it is the impossibility to control the semi-classical homology coefficients, because of their decoupling from the dynamics and their hyper-sensitivity to any perturbation.

- Observing macroscopic superpositions, requires an immense fine-tuning. Maybe this could be reached by talented physicists. However, thermal fluctuations always present, tend to perturb fine tuning, and if thermal fluctuation can't be prevented, observing a macroscopic superposition would require unreachable low temperatures or unreachable low interaction time. 

- eventually we conclude that both Everett and Bohr were right:
as Everett claimed, the only physical reality is the quantum state: a wave function.
And as Bohr claimed, measurement collapses the state to the observed state.
The 2 are compatible because the wave function is large for only one state and exponentially small for the others, which is interpreted as Bohr's collapse.

This happens not only if a human is looking, it happens whenever the system interacts with a macroscopic device that was metastable close to a wall of marginal stability (no need to have a phd as in Bell's joke). 
And in this paradigm, there is no "many worlds", the state is unique and is  the only physical reality, and it corresponds to a unique (up to exponentially damped alternatives) classical reality.

- Interpretation of the wave function $\psi(x) = \braket{x}{\psi}$:
we should 
replace
\begin{center}
$|\psi(x)|^2 =$ Probability of presence at $x$ 
\end{center}
by 
\begin{center}
$|\psi(x)|^2 =$  Probability of detector at $x$ evolving to  pointer state $\ket{\text{detected at } x}$.
\end{center}
Indeed, there is no notion of "presence" of a particle, there is no material--point--particle, particles have no position nor velocity, nor definite classical physical properties. There is only a wave function (a state) and interactions with macroscopic detectors that move  pointers. The probabilities apply only to the macroscopic pointers, not to the state itself.
Our human macroscopic reality, is made of macroscopic pointers, and this is why we perceive the world through Born's law.

- Let us mention a recent work \cite{siringo2026reasonobserveschrodingerscats}, based on statistical physics modelling of macroscopic devices. Somehow it can be making the link between our paradigm explaining the fundamental reason of apparent randomness, towards a time dependent statistical model producing collapse and Born's rule, and also compatible with those of \cite{Allahverdyan2024Teaching}.
Our paradigm here is not incompatible, on the contrary, semi-classical expansion is precisely the justification that we should use classical physics to find the critical trajectories, and then study their thimbles.

- Mirror symmetry: the variables useful to describe microscopic systems, are positions, impulsions of individual degrees of freedom: Wave functions and Hamiltonians are usually described in these variables.
In the semi-classical asymptotic regime, the good variables are actions of classical solutions, and homological data.
This is just a change of variables, but the latter are the good variables in the asymptotic regime, and they have a beautiful geometric meaning.
The change of variables that relates the two is a highly non-linear non-trivial non-continuous function.
This is in some way the same idea as "mirror symmetry" discovered in string theory: on one side (called A-model side) we have the physical variables, and "in the mirror", on the other side (called B-model side) we have a geometric space with its complex structure and its topology and homology.

In mirror symmetry, it is easier to understand the microscopic regime from the A-side, while the semi-classical limit is better understood in the B-side.

The beautiful fact is that in the asymptotic regime $\hbar \to 0$, the homology almost decouples from the dynamics. And this is the reason why the homology part is almost impossible to measure and control and is not necessarily reproducible, so it can be considered random.

- Tropical geometry: 
addition $a+b$ (superposition) in tropical geometry, is replaced by "on/off", i.e. taking the max: $a+b \to \operatorname{Argmax}(|a|,|b|)$.
In mirror symmetry and topological strings, it is known that "large" homology classes tend to be described by "tropical geometry".
Tropical geometry is thus the collapse phenomenon.
Tropical geometry is also deeply related to the theory of  "localization", it is something well studied in string theory and enumerative geometry, and this can be viewed as another way of understanding collapse.

- let us add some comment on the role of complex numbers: why do complex numbers play such an important role in quantum physics ?
Here we see that the homological description, can be done only by complexifying real variables, and the homological coefficients are fundamentally complex. 
We should consider $\RR$ as a Lagrangian submanifold of $\CC$, and the homological formalism requires the space of all Lagrangians with linear combinations of homology classes with complex coefficients. Complex numbers are unavoidable in the semi-classical setting. The exact semi-classical formula is exact only if we took all critical points and thimbles, including the complex ones, otherwise it is incomplete. Somehow it is only in $\CC$ that we can find all solutions of $S'(x)=0$.

- let us also make a comment regarding irreversibility: the set of all possible real trajectories is invariant by time reversal: if $\x(t)$ is a trajectory, then $\x(-t)$ is also a trajectory. If the Lagrangian is time-reversible, changing $t\to -t$ amounts to changing $S\to -S$. But when we complexify, only the trajectories such that $\Im S(\x(t))$ is not decreasing at $\infty$ should be allowed in the functional integral. This condition, not preserved by $S\to -S$ breaks reversibility, and in particular the thimbles are not time reversible ($S\to -S$  turns steepest descent paths into steepest ascent paths), the semi-classical formula is not time reversible in general.

- The formalism presented here is heuristic, the general homological mirror symmetry is yet one of the major conjectures in mathematics. However a precise rigorous mathematical formulation has been established in some cases, like random matrix theory, Chern-Simons quantum field theory, some conformal field theories, and some topological string theories, typically those where the localization formula has been rigorously established, but a more general mathematical construction is yet under development. 

- There are hypothesis made in our approach, let us clarify them:
one is that the semi-classical formula (called exact asymptotic formula, it is not an approximation but really an equality) is valid, this means that the formal series are summable, in practice we made the assumption that the perturbative series are resurgent. Resurgence has been proved for low dimensional systems (like 1D Schr\"odinger equation) or for some systems that have some sort of integrability (random matrices, topological strings and a few others). For example for Yang-Mills, the resurgence is a yet unproved conjecture.
The second hypothesis is that the unknowable homology coefficients are distributed isotropically, which leads to Born's rule.
Those 2 hypothesis sound very reasonable.

\section*{Aknowledgements}

I would like to thank Roger Balian, Jean-Daniel Bancal, Michel Bauer, Raphael Belliard,  Fran\c cois David, Philippe Di Francesco, Robin Kaiser, Nicolas Lopez, Sylvain Ribault for helpful discussions on the subject.

Even if the suport of my  ERC-SyG project, Recursive and Exact New Quantum Theory (ReNewQuantum) has finished in 2025, I would like to recall that the name "ReNewQuantum" refered to our claim that understanding the semi-classical limit with geometry (homology in fact) and the theory of resurgence, would allow to solve many deep issues in quantum physics. So this work is a logic fulfilment of this program.
Many of the ideas in this article came from the deep understanding of resurgence theory gained during that ERC project, and I thank my colleagues J\o rgen Ellegaard Andersen, Maxim Kontsevich and Marcos Mari\~no for their insights on resurgence, wall crossing and homology.

\smallskip
Artificial intelligence was not used to produce the scientific ideas in this article, it was used mostly for helping code tikz figures.

%
%
%
%
%
%

\section*{Appendix}

\appendix

\section{Random Matrix Coulomb gaz model}
\label{App:quarticRM}

We consider the following action
\bea
S &=& \int_{t_0}^{t_1} e^{\gamma t/m} \ dt \Big( \sum_{i=1}^N \left( \frac{m}{2}\dot x_i^2 -  V(x_i) + J s x_i \right) + \frac{q}{N} \sum_{i<j} \ln{((x_i-x_j)^2)} \Big).
\eea
It represents $N$ particles in a potential $V$, with a coupling $-Jsx$ to the observed system, a kinetic energy, and a Coulomb 2-body repulsive energy $q \ln{((x_i-x_j)^2)}$ (notice that we write $\ln{((x_i-x_j)^2)}$ instead of $2\ln{(|x_i-x_j|)}$ in order to depend analytically on $x_i$ for complexifying), and we assume that $q=O(1)$.
The coupling to the bath can be modeled by the dissipative term $e^{\gamma t/m}$.
The energy decreases with time, and the $N$ particles eventually reach an equilibrium configuration where $\dot x_i=0$, and minimizing the energy.
The energy to minimize is
\bea
\mathcal E &=& \sum_{i=1}^N \left(  V(x_i) - J s x_i \right) - \frac{q}{N} \sum_{i<j} \ln{((x_i-x_j)^2)} 
\eea
It is a well studied problem in potential theory, in Coulomb gaz theory, and in random matrices.
The solution for a quartic potential is explicitely known.

If $V(x) = \frac{t_4}{4} x^4 - \frac{t_2}{2} x^2$, in an equilibrium configuration, and in the large $N$ regime, $n_+$ particles tend to be at $x>0$ and $n_-=N-n_+$ tend to be at $x<0$.
They occupy to segments $[d,c]\cup[b,a]$, with a continuous density $\rho(x)$.
The filling fractions are
\bea
\frac{n_+}{N} &=& \frac12+\epsilon = \int_b^a \rho(x)dx \cr 
\frac{n_-}{N} &=& \frac12-\epsilon = \int_d^c \rho(x)dx .
\eea
The energy as a functional of the density is
\bea
\mathcal E[\rho] &=& \int (V(x)-Jsx)\rho(x)dx - q \int\int \ln{(x-x')^2} \rho(x)dx \rho(x')dx'.
\eea
We can minimize under a fixed $\epsilon$ constraint, and we find the corresponding energy as a function of $\epsilon$ and $s$:
\bea
F(s,\epsilon) = \min_{\rho, \ \epsilon=\text{fixed}} \mathcal E[\rho].
\eea
From the symmetry of the energy, we have 
\beq
F(-s,-\epsilon)=F(s,\epsilon).
\eeq
At $s=0$, the minimum is at $\epsilon=0$, and in that case,
the support of the density is symmetric and $[d,c]=[-a,-b]$, and the equilibrium density takes the form (see a random matrix textbook or lecture \cite{eynard2026randommatrices}):
\bea
\rho(x) = \frac{t_4}{2\pi} x\sqrt{(x^2-a^2)(x^2-b^2)}
\eea
and $a$ and $b$ are worth
\bea
a^2 = \frac{t_2}{t_4} + \sqrt{\frac{2}{q t_4}} 
\qquad , \qquad
b^2 = \frac{t_2}{t_4} - \sqrt{\frac{2}{q t_4}} .
\eea
At $\epsilon=0$ and $s=0$ we have
\bea
\frac{\partial F}{\partial \epsilon} &=& 0 \cr 
\frac{\partial F}{\partial s} &=& 0 \cr 
\frac{\partial^2 F}{\partial \epsilon^2} &=& \frac{\mathcal K'}{2\pi \mathcal K} =K >0 \cr 
\frac{\partial^2 F}{\partial \epsilon \partial s} &=& - \frac{J}{\mathcal K} \frac{a^2+b^2}{2} =-\chi <0 \cr 
\eea
where
\bea
\mathcal K &=& \int_{b}^a \frac{dx}{\sqrt{(a^2-x^2)(x^2-b^2)}} \cr 
\mathcal K' &=& \int_{-b}^b \frac{dx}{\sqrt{(x^2-a^2)(x^2-b^2)}} \cr 
\eea
For general $s,\epsilon$, the equilibrium density takes the form
\bea
\rho(x) = \frac{t_4}{2\pi} (x-x_0)\sqrt{-(x-a)(x-b)(x-c)(x-d)}
\eea
where $a>b>x_0>c>d$ are found by the following constraint:
\bea
t_4 (x-x_0)\sqrt{-(x-a)(x-b)(x-c)(x-d)} &=& t_4 x^3 - t_2 x -Js -1/qx+O(1/x^2) \cr 
\text{and} \qquad \int_{b}^a \rho(x)dx = \epsilon.
\eea
This makes 5 equations for 5 unknown and determines $a,b,c,d,x_0$ as functions of $s$ and $\epsilon$.
They can be expressed with elliptic functions, and $F(s,\epsilon)=\mathcal E[\rho]$ can thus be expressed in terms of elliptic functions.
But here, the exact expression doesn't matter.
What matters is that it has the form needed for the general paradigm to apply:
$F(-s,-\epsilon)=F(s,\epsilon)$, $F(0,\epsilon)$ is minimal at $\epsilon=0$, with $\partial^2 F/\partial\epsilon^2=K>0$ and of order 1, and $\partial^2 F/\partial\epsilon\partial s=-\chi<0$.

The thimbles for the matrix model Coulomb gaz have been computed (see for example \cite{eynard2026randommatrices}), and they are homotopic deformations of the $\Gamma_n$.

\printbibliography

\end{document}